%% file: main_ojvt.tex
\documentclass[journal]{IEEEtran}
\usepackage{cite}
\usepackage{amsmath,amssymb,amsfonts}
\usepackage{algorithmic}
\usepackage{graphicx,color}
\usepackage{textcomp}
\def\BibTeX{{\rm B\kern-.05em{\sc i\kern-.025em b}\kern-.08em
    T\kern-.1667em\lower.7ex\hbox{E}\kern-.125emX}}
\AtBeginDocument{\definecolor{ojcolor}{cmyk}{0.93,0.59,0.15,0.02}}

\usepackage[english]{babel}
\usepackage[utf8]{inputenc}
\usepackage{microtype}
\usepackage{nicematrix} 
\usepackage{Contents/yaacro}
\usepackage{booktabs}
\usepackage{siunitx}
\usepackage{nicefrac}
\usepackage{amsthm}		
\usepackage{multirow}	
\usepackage{multicol}
\usepackage{hyperref}
\usepackage{tabularx}

\usepackage{threeparttable}
\usepackage{makecell}

\usepackage[caption=false,font=footnotesize]{subfig}

\usepackage{dutchcal}

\newtheorem{theorem}{Theorem}
\newtheorem{corollary}{Corollary}
\newtheorem{lemma}{Lemma}

\usepackage{pifont}
\usepackage{xcolor}

\newcommand{\xmark}{\text{\ding{55}}}

\newcommand\ceil[1]{\lceil#1\rceil}

\DeclareRobustCommand{\rchi}{{\mathpalette\irchi\relax}}
\newcommand{\irchi}[2]{\raisebox{\depth}{$#1\chi$}} 

\allowdisplaybreaks

\begin{acgroupdef}[list=acronimos]
	\acdef{CNPq}{Conselho Nacional de Desenvolvimento Científico e Tecnológico}
	\acdef{CAPES}{Coordenação de Aperfeiçoamento de Pessoal de Nível Superior}
	\acdef{FAPEMIG}{Fundação de Amparo à Pesquisa do Estado de Minas Gerais}
	\acdef{FAPESP}{Fundação de Amparo à Pesquisa do Estado de São Paulo}
	\acdef{AHS}{Automated Highway Systems}
	\acdef{ACC}{Adaptive Cruise Control}
	\acdef{CACC}{Cooperative Adaptive Cruise Control}
	\acdef{V2V}{Vehicle-to-Vehicle}
	\acdef{V2I}{Vehicle-to-Infrastructure}
	\acdef{V2X}{Vehicle-to-Everything}
	\acdef{IFT}{Information Flow Topology}
	\acdef{PF}{Predecessor Following}
	\acdef{PFL}{Predecessor Following Leader}
	\acdef{BD}{Bi-directional}
	\acdef{BDL}{Bidirectional Leader}
	\acdef{TPF}{Two Predecessor Following}
	\acdef{TPFL}{Two Predecessor Following Leader}
	\acdef{rPFL}{$r$ Predecessor Following Leader}
	\acdef{CD}{Constant Distance}
	\acdef{BIBO}{Bounded-Input Bounded-Output}
	\acdef{IoV}{Internet of Vehicles}
	\acdef{VANETs}{Vehicular Ad-hoc Networks}
	\acdef{V2V}{Vehicle-to-Vehicle}
	\acdef{IoT}{Internet of Things}
	\acdef{DSRC}{Dedicated Short Range Communication}
	\acdef{LQR}{Linear Quadratic Regulator}
	\acdef{LQG}{Linear Quadratic Gaussian}
	\acdef{ARE}{Algebraic Riccati Equation}
	\acdef{CPS}{Cyber-Physical Systems}
	\acdef{TCPS}{Transportation Cyber-Physical Systems}
	\acdef{LMIs}{Linear Matrix inequalities}
	\acdef{TF}{Transfer Function}
	\acdef{GUAS}{Global Uniform Asymptotic Stable}
	\acdef{CQLF}{Common Quadratic Lyapunov Function}
	\acdef{SPR}{Strictly Positive Real}
\end{acgroupdef}

\begin{document}

\title{Stability of the Formation of Vehicular Platoons Under Communication Disruptions}

\author{
    \IEEEauthorblockN{Emerson A. da Silva\IEEEauthorrefmark{1}, Leonardo A. Mozelli\IEEEauthorrefmark{1}, Armando A. Neto\IEEEauthorrefmark{1}, and Fernando O. Souza\IEEEauthorrefmark{1}\\}
    \IEEEauthorblockA{\IEEEauthorrefmark{1}Department of Electronics Engineering, Universidade Federal de Minas Gerais, Belo Horizonte, Brazil\\
    Email: \{eas2011,lamoz,aaneto,fosouza\}@ufmg.br}
}

\maketitle


\begin{abstract}
The stability of autonomous vehicular platooning is addressed. The effectiveness of platooning critically depends on reliable inter-vehicle communication, which becomes challenging due to various factors, including vehicle motion, packet loss, time delays, interferences, etc. In critical situations, data exchange can be disrupted, leading to changes in the communication topology. Therefore, we address stability of platooning under dynamic communication topologies, ensuring formation integrity despite intermittent connectivity. Leveraging from robust and switching control theories, we propose a control design algorithm that ensures platoon stability and null distance error in the formation, under finite changes among known topologies. The algorithm is simple, relying on the verification of inequalities and eigenvalues signals, and scales linearly with the size of the set of possible topologies. Our findings, validated in the \emph{CARLA} vehicular simulator, illustrate that the proposed controller sustains formation stability under simultaneous disturbances and abrupt communication topology changes. This resilience can ensure safe and efficient platoon operation in real-world scenarios where communication reliability is uncertain.	
\end{abstract}


\maketitle



\section{Introduction}
\label{sec:Introduction}
\input{Contents/Sections/2_introduction}

\section{Related Studies}
\label{sec:RelatedWorks}
\input{Contents/Sections/3_related_works}

\section{Problem Statement}
\label{sec:ProblemDefinition}
\input{Contents/Sections/4_probem_def.tex}

\section{Main Results}
\label{sec:StabilityAnalysis}
\input{Contents/Sections/5_stability_analysis.tex}

\section{Numerical Simulations and Analysis}
\label{sec:ResultsAnalysis}
\input{Contents/Sections/6_results_analysis.tex}

\section{Conclusion}
\label{sec:Conclusion}
\input{Contents/Sections/7_conclusions.tex}




\bibliographystyle{IEEEtran}
\bibliography{references_kharitonov}

\end{document}

%% file: Contents/Sections/2_introduction.tex
\begin{figure}[ht]
    \centering
    \includegraphics[width=\linewidth]{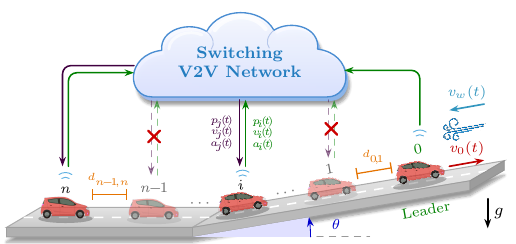} \\[.2cm]
    \includegraphics[width=\linewidth]{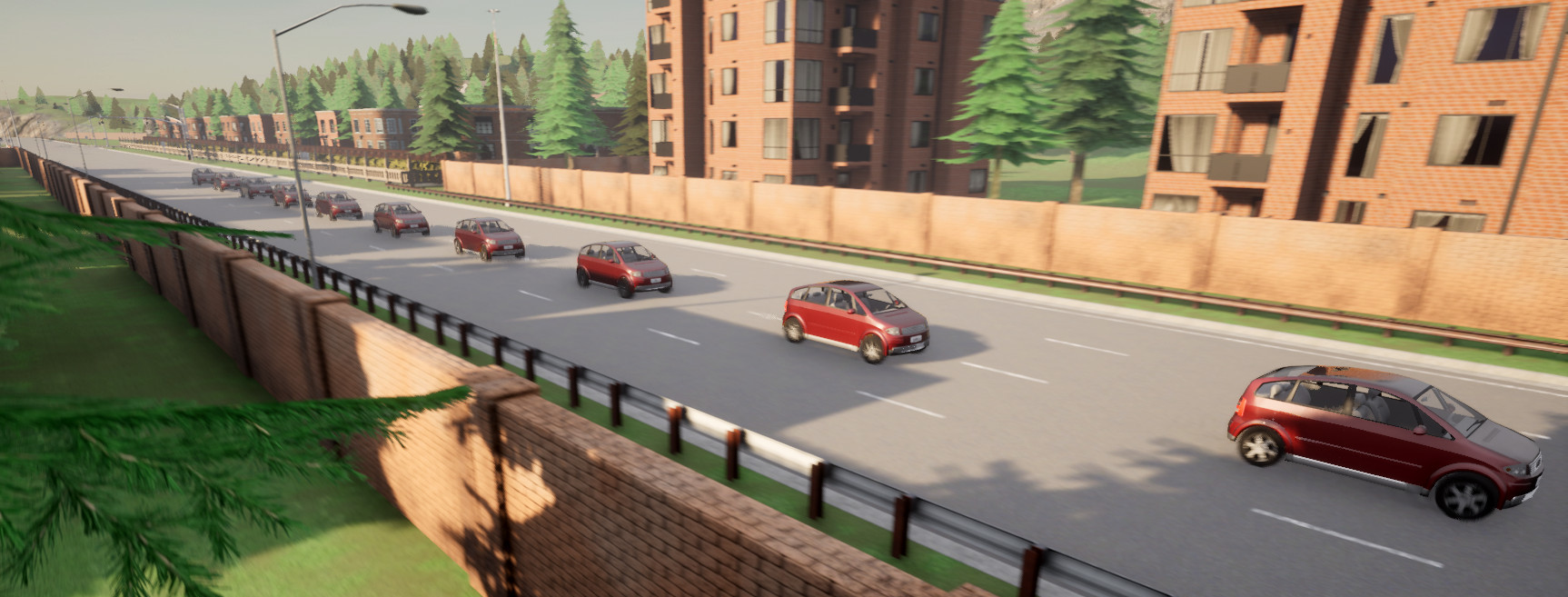}
    \caption{Diagram of the formation control of a platoon under switching communication and disturbances, road slope $\theta(t)$, wind speed $v_{w}(t)$, and parametric uncertainties (above). Simulation of the platoon in the \emph{CARLA} software (below).}
    \label{fig:carla_simulator}
\end{figure}

The growing complexity in modern transportation has led to the emergence of \ace{TCPS}, where physical processes such as vehicle motion and traffic flow are integrated with advanced cyber capabilities, including real-time data processing, sensing, communication, and automatic control.
In this context, \emph{vehicular platoons} is one of the most promising examples of \ac{TCPS}, i.e., the formation of groups of autonomous or semi-autonomous vehicles, typically cars or trucks, that travel closely together in a coordinated manner, connected through wireless communication, with the leading vehicle setting the speed, braking, and other driving references to the followers \cite{Jia_2016_Article}, as illustrated in Fig.~\ref{fig:carla_simulator}.
Platooning is a critical component of future smart transportation systems because it can enhance fuel efficiency and improve road safety and throughput.

\ace{V2V} communication lies at the core of \ac{TCPS}, enabling vehicles within a platoon to share real-time data such as speed, acceleration, and braking signals. This allows the following agents to synchronize their movements with the leader, minimizing the delays, typically associated with human reaction times or spatial propagation across the string, and reducing the risk of collisions. However, the reliability and safety of such systems are heavily dependent on the underlying communication architecture, particularly the ability to maintain stable and resilient communication in dynamic environments. Failures in the communication network can lead to platoon instability, compromising safety and efficiency.

To address these challenges, this paper proposes a control law design methodology to ensure platoon formation under communication switching conditions caused by connection failures. Since the platoon communication network is typically modeled as a finite undirected graph, we leverage graph theory to characterize the network topology through a set of matrices that define its properties—an approach well-established in the literature \cite{Zheng_2016_Article,Souza_2020_Article,SilvaCEE25}. Beyond existing studies, we analyze topology switching induced by communication disruptions by examining the graph matrices' characteristics via Kharitonov’s theorem, ensuring robustness against structural changes.  We also provide formal grounds to verify the resilience of the proposed controller under finite switches within known communication topologies. 

In summary, the key contribution of this paper is a simple controller design algorithm: analitic, deterministic, and based on the verification of some inequalities and eigenvalues computation. Another advantage is that it scales linearly with the size of the set of possible topologies.

The remainder of this paper is structured as follows. Sec.~\ref{sec:RelatedWorks} reviews the recent literature on platooning systems and related network issues. Sec.~\ref{sec:ProblemDefinition} defines the problem regarding the vehicle model, the network topology, the proposed control law, introducing interval systems, and formulates the platoon error dynamics. Sec.~\ref{sec:StabilityAnalysis} outlines the controller design conditions that ensure resilience to changes in the communication network. In Sec.~\ref{sec:ResultsAnalysis}, we present and discuss realistic simulation scenarios to validate the proposal. Sec.~\ref{sec:Conclusion} provides conclusions and suggestions for future research.

%% file: Contents/Sections/3_related_works.tex
\begin{figure}
    \centering
    \includegraphics[width=0.95\linewidth]{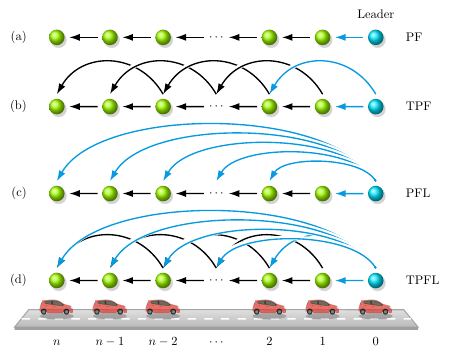}
    \caption{Main topologies usually considered in studies for information flow: (a) \ace{PF}, (b) \ace{TPF}, (c) \ace{PFL}, and (d) \ace{TPFL}.}
    \label{fig:Topologies}
\end{figure}

Communication is paramount for \ac{TCPS}. The absence of information from neighboring vehicles can compromise performance or even cause instability. \ac{V2V} networks are usually required in platooning, adding a dynamic component to the communication topology that must be considered, since vehicles can leave or join at intersections, mixed-traffic and non-cooperative infrastructure can split the platoon, and wireless channels may have imperfections \cite{Godinho_2023_Article}. This motivates research into the impacts of both intentional and unintentional changes in the communication topology of vehicular platoons, whose main configurations are shown in Fig.~\ref{fig:Topologies}. 

Some studies focus on specific configurations and changes in information flows. Recently, a study \cite{Wang_2022_Article} contemplates the case of a single malfunctioning agent that stops sending and receiving information. This analysis is limited to \ac{PF} and \ac{PFL} topologies, and the authors propose a switching control law that modifies the abnormal vehicle protocol and the platoon spacing. Another study \cite{Harfouch_2018_Article} proposes a \ac{CACC} strategy to address total communication loss scenarios by switching from a fixed \ac{PF}-based topology to a traditional \ac{ACC} controller, where there is no \ac{V2V} communication, and increasing the inter-vehicle spacing for safety, treating heterogeneity as a parametric uncertainty. More general scenarios, including malicious attacks on the network, are considered in \cite{Zhao_2022_Articlea}. A dynamic event-triggered controller is proposed in \cite{Han_2024_Article} for homogeneous platoons to save communication resources, ensure robustness to parameter uncertainty, and provide resilience against Denial-of-Service (DoS) attacks that disrupt \ac{V2V} communication links. However, only for directed communication topologies. To mitigate these disturbances, the network is endowed with a recovery mechanism. Similarly, \cite{Wang_2024_Articlea} designed a distributed adaptive event-triggered controller robust to random spoofing cyber-attacks and parametric uncertainty while optimizing network resource use. However, this approach is limited to the \ac{PFL} topology, and extending it to switching and time-varying communication networks is challenging due to constraints imposed by triggered intervals. In \cite{Li_2018_Articleb}, vehicles are modeled as double integrators, and the topologies are regarded as bidirectional since the authors assume undirected graphs. In contrast, \cite{Li_2020_Articlea} examines look-ahead topologies, where each agent only receives information from predecessors. Although both studies use distinct control strategies, they share the approach of treating topology switches as disturbances that are compensated within finite time.

Other studies aim independent analysis regarding the topology transition. In \cite{Gao_2020_Article}, the research extends to general topologies, proposing \ac{LMIs} conditions to verify, \emph{a posteriori}, if the control gains can ensure platoon stability after abrupt switches. The study \cite{Gao_2018_Article} employs a distributed adaptive sliding mode controller via LMI design to handle general directed and undirected uncertain communication topologies, requiring only prior knowledge of eigenvalues bounds. In \cite{Wu_2020_Article}, the authors aim for a controller design agnostic to the employed topology using the sliding mode controller technique, with the drawback of needing to observe the leader's velocity. This independence of the topology is further explored in \cite{Neto_2024_Article}, where a Deep Reinforcement Learning strategy is applied to design Neural Network-based controllers to generalized look-ahead topologies. In this line, \cite{Wen_2024_Article} uses a data-driven approach with reinforcement learning adaptive optimal control to address unmodeled vehicle dynamics, unknown external disturbances, and general communication topologies. Although it considers heterogeneous dynamics and does not require eigenvalue bounds, it is not resilient to communication failures and assumes a double integrator dynamics, neglecting the inertial lag in the powertrain dynamics.

Regarding more general topologies, \cite{Xu_2022_Article} addresses the issue of switches in heterogeneous platoons using a Markov process model, where each state denotes a topology with assigned transition probabilities, and the control design is based on LMIs. The disadvantages include the need to model topological transitions beforehand and the dependency of the algorithm feasibility on the platoon size. For look-ahead topologies, \cite{Zhao_2021_Article} proposes a detailed model incorporating practical effects such as commutation periods, communication delays, and energy consumption. The study concludes that as the switching period decreases, performance deteriorates, and energy consumption increases. Study \cite{Wang_2024_Article} proposes an adaptive fault-tolerant controller to handle actuator faults for nonlinear homogeneous vehicle dynamics, switching and intermittent communication failures, but it is limited to double integrator dynamics.

While significant research has addressed communication challenges in platoon-based \ac{V2V} networks, few studies comprehensively tackle robustness against both external disturbances and dynamic topology switching. Existing literature often focuses on restricted topologies or specialized control strategies, limiting their applicability. To bridge this gap, our approach ensures robust rejection of constant and persistent disturbances while adapting to varying network topologies. The proposed controller and its design methodology remain remarkably simple, requiring only knowledge of the topology's eigenvalue bounds—making it largely agnostic to specific network configurations.

%% file: Contents/Sections/4_probem_def.tex
%

Notation: $\mathbb{N}$, $\mathbb{R}$, $\mathbb{R}_{>0}$, and $\mathbb{C}$ denote the sets of natural, real, strictly positive real, and complex numbers, respectively. Vectors and matrices are denoted by bold lowercase and uppercase letters, respectively, with $(\cdot)^\top$ and $(\cdot)^{-1}$ representing the transpose and inverse, and $[\mathbf{A}]_{ij}$ denoting the $(i,j)$-th entry of $\mathbf{A}$. For a symmetric matrix $\mathbf{P} = \mathbf{P}^\top$, $\mathbf{P} > 0$ ($\mathbf{P} < 0$) indicates positive (negative) definiteness. $\mathbf{I}_n$ is the $n \times n$ identity matrix, $\mathbf{1}_{n} \in \mathbb{R}^{n}$ is a vector of ones, and $\Omega^{ij} \in \mathbb{R}^{n \times m}$ is a matrix of zeros except for a single $1$ at entry $(i,j)$. $\operatorname{diag}\{\cdot\}$ denotes a (block-)diagonal matrix. For $\mathbf{A} = [a_{ij}] \in \mathbb{R}^{n \times m}$ and $\mathbf{B} \in \mathbb{R}^{r \times l}$, $\mathbf{A} \otimes \mathbf{B} = [a_{ij} \mathbf{B}] \in \mathbb{R}^{rn \times ml}$ is the Kronecker product. $\det(\mathbf{A})$ and $\operatorname{adj}(\mathbf{A})$ denote the determinant and adjugate of $\mathbf{A}$, respectively. For $z \in \mathbb{C}$, $j = \sqrt{-1}$ is the imaginary unit, while $\operatorname{Re}(z)$, $\operatorname{Im}(z)$, $z^{*}$, and $|z|$ denote its real part, imaginary part, complex conjugate, and modulus. $\|\cdot\|_{2}$ denotes the Euclidean norm. $\lambda_{i}(\mathbf{A})$ is the $i$-th eigenvalue of $\mathbf{A}$, with $\underline{\lambda} = \min_{i \in \mathcal{N}} \lambda_{i}(\mathbf{A})$ and $\overline{\lambda} = \max_{i \in \mathcal{N}} \lambda_{i}(\mathbf{A})$. $\mathcal{N} = \{1, 2, \dots, n\}$ is the set of followers and $\Gamma_l = \{1, 2, \dots, l\}$ is the set of topologies. $\lceil \cdot \rceil$ denotes the ceiling operator, and $\triangleq$ means ``defined as.''

\subsection{Longitudinal Dynamics and Vehicle Control}
	
    The vehicle dynamics is described by the model presented in~\cite{SilvaCEE25}, assuming rigid and symmetric vehicle bodies with negligible tire slip, pitching, and yaw moments. Additionally, this paper considers the effects of wind speed and road slope on the dynamics, as follows:
    %
    %
    %
    %
    \begin{align}
        \dot{p}_{i}(t) \! &= \! v_{i}(t) \\
        \dot{v}_{i}(t) \! &= \! \frac{\eta_{i} T_{i}(t)}{m_{i} r_{i}} \! - \! \frac{\rho c_{i} \overline{v}_{i}^2(t)}{2 m_{i}} \! -g \! \left( \sin{\theta_{i}(t)} \! + \! \mu_{i} \cos{\theta_{i}(t)} \right)\! \label{eq:NonLinearLongitudinalModel} \\
        \dot{T}_{i}(t) \!&= \nicefrac{1}{\zeta_i} \left( T_{i}^{d}(t) - T_{i}(t) \right) \label{eq:PowertrainDynamics}
    \end{align}
    \noindent where the subscript $i$ denotes the $i$-th vehicle, $p_{i}(t)$ is the position in $[\si{\m}]$, $v_{i}(t)$ is the velocity in $[\si{\m/\s}]$, with $\dot{v}_{i}(t) = a_{i}(t)$ representing the acceleration in $[\si{\m/\s^{2}}]$, $\overline{v}_{i}(t) \! = \! v_{i}(t) \! + \! v_{w}(t)$, where $v_{w}(t)$ is the wind speed in $[\si{\m/\s}]$, the mass is denoted by $m$ in $[\si{\kg}]$, the drive-line mechanical efficiency by $\eta$, $r$ is the tire radius in $[\si{\m}]$, $\rho$ is the air density in $[\si{\kg/\m^{3}}]$, $c$ is the aerodynamic drag coefficient, $g$ is the acceleration due to gravity in $[\si{\m/\s^{2}}]$, $\mu$ is the rolling resistance coefficient, $\theta_{i}(t)$ is the road inclination in degrees. $T_{i}^{d}(t)$ and $T_{i}(t)$ denote the desired and actual acceleration/braking torque in $[\si{\N \cdot \m}]$, respectively, and $\zeta_i$ is the power-train time constant in $[\si{\s}]$. These represent nominal parameter values.
    
    Additionally, using the feedback linearization technique \cite{SilvaCEE25}, the acceleration dynamics is given as
    \begin{equation}\label{eq:AccLinearDynamics}
        \zeta_{i} \dot{a}_{i}(t) = \mathsf{u}_{i}(t) - a_{i}(t) + w_{i}(t). \\
    \end{equation}
    \noindent where $\mathsf{u}_{i}(t)$ is a new control input, used to keep the desired inter-vehicle spacing, and the term $w_{i}(t)$ encapsulates the external disturbances and residues from the imperfect linearization process. Furthermore, the control law in \eqref{eq:AccLinearDynamics} that governs the platoon formation is formulated as
    \begin{equation}\label{eq:DistribControlLaw}
        \mathsf{u}_{i}(t) = \zeta_{i} u_{i}(t) + (1 - \zeta_{i}) a_{i}(t)
    \end{equation}
    \noindent where
    \begin{equation}\label{eq:ControlLaw}
         u_{i}(t) = \sum\nolimits_{j \in \mathbb{G}_{i}} \underline{\Delta} \phi_{i j}(t) + \underline{\Delta} p_{i j}(t) + \underline{\Delta} v_{i j}(t) + \underline{\Delta} a_{i j}(t)
    \end{equation}
	\begin{alignat*}{2}
		& \underline{\Delta} \phi_{i j}(t) \! = \! \frac{\kappa_{\phi}}{\kappa_{p}} \!\! \int_{0}^{t} \!\!\! \underline{\Delta} p_{i j}(\tau) d\tau \!, &\qquad \!\!\!\!\!\!\!\!
		& \underline{\Delta} v_{i j}(t) \! = \! \kappa_{v} \! \left(\! v_{j}(t) \! - \! v_{i}(t) \!\right)\!, \\
		& \underline{\Delta} p_{i j}(t) \! = \! \kappa_{p} \! \left(\! p_{j}(t) \! - \! p_{i}(t) \! - \! d_{i j} \!\right)\!, &\qquad \!\!\!\!\!\!\!\!
		& \underline{\Delta} a_{i j}(t) \! = \! \kappa_{a} \! \left(\! a_{j}(t) \! - \! a_{i}(t)  \!\right) \!.
	\end{alignat*}
    \noindent where $\kappa_{\#}$, $\# \in \{\phi, p, v, a\}$ the controller gains, $d_{i j}$ is a desired inter-vehicle spacing between vehicles $i$ and $j$, and $\mathbb{G}_{i}$ is the set of connected neighboring cars, given by \eqref{eq:ConnectedSet}. 
	%
    
    As expected, the proposed control law relies on the state information of the $i$-th vehicle relative to the states of its neighboring vehicles and on the desired fixed spacing between vehicles. 
    
    The control law~\eqref{eq:DistribControlLaw} incorporates the term $u_i(t)$ to achieve both desired inter-vehicle spacing and disturbance rejection, while its structure ensures compatibility with heterogeneous platoons and, as we will see further, independence from vehicle-specific power-train dynamics in the proposed design-methodology. The integral of the spacing errors in $u_i(t)$ ensures that the platoon adheres to the spacing policy, achieving zero spacing errors in steady-state and effectively rejecting constant and persistent disturbances affecting multiple vehicles, see \cite{SilvaCEE25}.

\subsection{Vehicle-to-Vehicle communication}\label{sec:network}
	
    The platoon communication network is modeled as a finite directed acyclic graph $\mathcal{G}_{n+1} = \{ \mathcal{V}, \mathcal{E}, \mathcal{A} \}$, composed of a set of $n+1$ nodes $\mathcal{V} = \{\nu_{0}, \nu_{1}, \dots, \nu_{n}\}$, denoting the vehicles, a set of edges $\mathcal{E} = \mathcal{V} \times \mathcal{V}$, representing a connection link. The graph properties are usually characterized by a set of matrices, namely the Adjacency, Pinning, Degree, and Laplacian.
    
    \begin{enumerate}
        \item The Adjacency matrix $\mathcal{A} \! = \! [\mathcal{a}_{ij}] \! \in \! \mathbb{R}^{n \times n}$ indicates a connection between the followers and is defined as
            \begin{equation*}
                \boldsymbol{\mathcal{A}} = \sum\limits_{i=1}^{n} \sum\limits_{j=1}^{n} \boldsymbol{\Omega}^{ij} \mathcal{a}_{i j}, \qquad
                \mathcal{a}_{ij} \! = \! \begin{cases} 
                    \! 1, & i \! \leftarrow \! j \\
                    \! 0, & i \! \nleftarrow \! j
                \end{cases}
            \end{equation*}
            \noindent where $i \! \leftarrow \! j$ denotes that node $j$ sends information to node $i$, $i \! \nleftarrow \! j$ denotes otherwise, and $\mathcal{a}_{ij} \! = \! 0$, $\forall i = j $.
        \item The Pinning matrix $\mathcal{P} \! = \! \operatorname{diag}\{\mathcal{p}_{1}, \mathcal{p}_{2}, \dots, \mathcal{p}_{n}\} \! \in \! \mathbb{R}^{n \times n}$ denotes a connection between the followers and the leader
          \begin{equation*}
        	\mathbcal{P} = \sum_{i=1}^{n} \boldsymbol{\Omega}^{ii} \mathcal{p}_{i}, 
        	\qquad
        	\mathcal{p}_{i} = \begin{cases} 
        		1, & i \! \leftarrow \! 0, \\ 
        		0, & i \! \nleftarrow \! 0.
        	\end{cases}
        \end{equation*}
        \item The Degree matrix $\mathcal{D} = \operatorname{diag}\{\mathcal{d}_{1}, \mathcal{d}_{2}, \dots, \mathcal{d}_{n}\} \in \mathbb{R}^{n \times n}$, where $\mathcal{d}_{i} = \sum_{k = 1}^{n} \mathcal{a}_{ik}$, represents the in-degree of each node, and is also denoted as $\mathcal{D} = \sum_{i=1}^{n} \boldsymbol{\Omega}^{ii} \mathcal{d}_{i}$.

        %
        \item The Laplacian matrix $\mathcal{L} \! = \! [\mathcal{l}_{ij}] \in \mathbb{R}^{n \times n}$ is defined as in terms of the Adjacency and Degree as $\mathcal{L} \! = \! \mathcal{D} \! - \! \mathcal{A}$.
    \end{enumerate}
    The set of neighboring node vehicles connected to vehicle $i$ is denoted by $\mathbb{I}_{i} = \{ j \in \{1,2,\dots,n\} | \mathcal{a}_{ij} = 1 \}$. If the $i$-th vehicle receives information from the leader, \textit{i.e.}, if it is pinned to the leader, then $\mathcal{p}_{i} = 1$, and $\mathbb{P}_{i} = \{ j = 0 | \mathcal{p}_{i} = 1 \}$. Thus, the set of all neighboring vehicles connected to $i$ is
    \begin{equation}\label{eq:ConnectedSet}
    	\mathbb{G}_{i} \! = \! \mathbb{I}_{i} \! \cup \! \mathbb{P}_{i} \! = \! \{ j \! \in \! \{1,2,\dots,n\} | \mathcal{a}_{ij} \! = \! 1 \} \! \cup \! \{ j \! = \! 0 | \mathcal{p}_{i} \! = \! 1 \}
    \end{equation}
\subsection{Platoon Formation Error Dynamics}

Before presenting the platoon formation error dynamics, note that
the vehicle linear model~\eqref{eq:AccLinearDynamics} combined with \eqref{eq:DistribControlLaw} can be rewritten as
    \begin{align}
        \dot{\mathbf{x}}_{i}(t) &= \mathbf{A} \mathbf{x}_{i}(t) + \mathbf{B} u_{i}(t) + \mathbf{B} w_{i}(t),        
    \end{align}
    %
    \begin{equation*}
        \arraycolsep=2pt\def\arraystretch{1}
	\mathbf{x}_{i}(t) \! = \!\! \left[\begin{array}{c}
		   \phi_{i}(t) \\ \hline
    		p_{i}(t) \\
    		v_{i}(t) \\
    		a_{i}(t)
    	\end{array}\right]\!, \qquad 
        \mathbf{A} \! = \!\! \begin{bNiceArray}{c|ccc}
        	0 & 1 & 0 & 0 \\ \hline
        	0 & 0 & 1 & 0 \\
        	0 & 0 & 0 & 1 \\
        	0 & 0 & 0 & -1
        \end{bNiceArray}\!, \qquad \mathbf{B} \! = \!\!\left[\begin{array}{c}
            0 \\ \hline
            0 \\
            0 \\
            1 \end{array}\right]\!,  		
    \end{equation*}
    where $\phi_{i}(t) \! = \! \int_{0}^{t} p_{i}(\tau) d\tau $, and the the control law~\eqref{eq:ControlLaw} as
    %
    %
    \begin{align}
        u_{i}(t) &= - \! \arraycolsep = 1pt\def\arraystretch{1} \left[\begin{array}{c}
                  \kappa_{\phi}\\ \hline
                \kappa_{p} \\
                \kappa_{v} \\
                \kappa_{a} \end{array}\right]^{\top} \!\!\!\! \sum\limits_{j \in \mathbb{G}_{i}} \left[\begin{array}{c}
                \phi_{i}(t) \\ \hline
                p_{i}(t) \\
                v_{i}(t) \\
                a_{i}(t)
            \end{array}\right] \! - \! \left[\begin{array}{c}
                \phi_{j}(t) \\ \hline
                p_{j}(t) \\
                v_{j}(t) \\
                a_{j}(t)
            \end{array}\right] \! + \! \left[\begin{array}{c}
                d_{i j} t \\ \hline
                d_{i j} \\
                0 \\
                0 \end{array}\right]\nonumber \\
                &= \! - \mathbf{k}^{\top} \! \sum\limits_{j \in \mathbb{G}_{i}} \mathbf{x}_{i}(t) \! - \! \mathbf{x}_{j} (t) \! + \! \boldsymbol{\delta}_{i j}(t) \triangleq - \mathbf{k}^{\top} \boldsymbol{\epsilon}_{i}(t) \label{eq:DistribControlLawErrorVector}
    \end{align}
    \noindent where $\mathbf{k}^{\top} = \arraycolsep=2pt\def\arraystretch{1}\begin{bmatrix} \kappa_{\phi} & \kappa_{p} & \kappa_{v} & \kappa_{a} \end{bmatrix}$ and $\boldsymbol{\delta}_{ij}(t) = \arraycolsep=2pt\def\arraystretch{1}\begin{bmatrix} d_{i j} t & d_{i j} & 0 & 0 \end{bmatrix}^{\top}$ are the control gain and the desired distance vectors, respectively, and $\boldsymbol{\epsilon}_{i}(t) = \sum\nolimits_{j \in \mathbb{G}_{i}} \mathbf{x}_{i}(t) \! - \! \mathbf{x}_{j} (t) \! + \! \boldsymbol{\delta}_{i j}(t)$.
    Note that the proposed control law ensures the vehicle linearized model remains independent of the power-train time constant, $\zeta_i$.

Therefore, the overall closed-loop form of the platoon formation error dynamics can be written as~\cite{SilvaCEE25}
    \begin{align}
		\dot{\widetilde{\boldsymbol{\rchi}}}(t) &= \bigl\{ \mathbf{I}_{n} \otimes \mathbf{A} - \mathcal{H} \otimes \mathbf{B} \mathbf{k}^{\top} \bigr\} \widetilde{\boldsymbol{\rchi}}(t) + \widehat{\mathbf{B}} \boldsymbol{\mathcal{W}}(t) \nonumber \\ %
		 &= \widetilde{\mathbf{A}} \widetilde{\boldsymbol{\rchi}}(t) + \widehat{\mathbf{B}} \boldsymbol{\mathcal{W}}(t). \label{eq:ClosedLoopFormationErrorDynamics}
    \end{align}
    \noindent with $\widetilde{\mathbf{A}} = \mathbf{I}_{n} \otimes \mathbf{A} - \mathcal{H} \otimes \mathbf{B} \mathbf{k}^{\top}$, $\mathcal{H} = \mathcal{L} + \mathcal{P}$,  $\mathcal{L} = \mathcal{D} - \mathcal{A}$,  $\widehat{\mathbf{B}} = \mathbf{I}_{n} \otimes \mathbf{B}$,
$\boldsymbol{\mathcal{W}}(t) \! = \! \begin{bmatrix} w_{1}(t) \!\! & \!\! w_{2}(t) \!\! & \!\! \cdots \!\! & \!\! w_{n}(t) \end{bmatrix}^{\top}$, and $ \widetilde{\boldsymbol{\rchi}}(t) = \boldsymbol{\rchi}(t) - \boldsymbol{\rchi}^{\star}(t),
$
where
$
\boldsymbol{\rchi}(t) \! = \! \begin{bmatrix} \mathbf{x}_{1}(t) \!\! & \!\! \mathbf{x}_{2}(t) \!\! & \!\! \cdots \!\! & \!\! \mathbf{x}_{n}(t) \end{bmatrix}^{\top}$ 
and
$\boldsymbol{\rchi}^{\star}(t)$ denotes the desired reference trajectory as 
    \begin{equation*}
        \boldsymbol{\rchi}^{\star}(t) = \mathbf{1}_{n} \otimes \mathbf{x}_{0}(t) - \boldsymbol{\Xi}_{0}(t),
    \end{equation*}
and $\boldsymbol{\Xi}_{0}(t)$ represents the desired formation distance of each vehicle concerning the leader
    \begin{equation*}
        \boldsymbol{\Xi}_{0}(t) = \begin{bmatrix} \boldsymbol{\delta}_{0 1}(t) \!\! & \!\! \boldsymbol{\delta}_{0 2}(t) \!\! & \!\! \cdots \!\! & \!\! \boldsymbol{\delta}_{0 n}(t)
        \end{bmatrix}^{\top} \!\! \in \mathbb{R}^{4 n}, 
    \end{equation*}
    \noindent where $\arraycolsep=2.5pt\def\arraystretch{1}\boldsymbol{\delta}_{0 i}(t) \! = \! \begin{bmatrix} d_{0 i} t & d_{0 i} & 0 & 0 \end{bmatrix}^{\top}$, $d_{0 i} \! = \! \sum_{k = 0}^{i-1} \left( d_{k,k+1} \! + \! l_{k} \right) \! - \! l_{0}$ is the front to rear bumper distance between the leader and the $i$-th follower, and $l_{j}$ is the length of the $j$-th vehicle.
	

In~\eqref{eq:ClosedLoopFormationErrorDynamics}, the closed-loop matrix $\widetilde{\mathbf{A}}$ assumes a fixed communication topology. To model topology variations induced by communication disruptions, we introduce a piecewise constant switching signal
\begin{equation}
	\label{eq:SwitchingSignal}
	\gamma(t) : [0,\infty) \rightarrow \Gamma_l,
\end{equation}
which has finitely many discontinuities (switching instants) on every bounded time interval and specifies the active topology at each instant~$t$. Consequently, the graph matrix $\mathcal{H}$ becomes mode-dependent, \textit{i.e.}, $\mathcal{H}(\gamma(t)) = \mathcal{L}(\gamma(t)) + \mathcal{P}(\gamma(t))$, and the closed-loop matrix takes the switched form $\widetilde{\mathbf{A}}(\gamma(t)) \triangleq \mathbf{I}_n \otimes \mathbf{A} - \mathcal{H}(\gamma(t)) \otimes \mathbf{B}\mathbf{k}^\top$. For internal stability analysis, the disturbance-free switched platoon error dynamics
\begin{equation}
	\dot{\widetilde{\boldsymbol{\rchi}}}(t) = \widetilde{\mathbf{A}}(\gamma(t))\widetilde{\boldsymbol{\rchi}}(t),
	\label{eq:ClosedLoopSwithcErrorDynamics}
\end{equation}
\noindent is obtained by setting $\boldsymbol{\mathcal{W}}(t) = \mathbf{0}$ in~\eqref{eq:ClosedLoopFormationErrorDynamics}.

\subsection{Control Objectives}\label{sec:goals}

We aim to achieve the following control objectives:
\begin{itemize}
    \item[~~$i)$]\!\! Internal stability: ensure the platoon members maintain a desired formation with zero spacing errors and synchronized speed:
    \begin{equation*}
       \left\| \boldsymbol{\epsilon}_{i}(t) \right\|_{2} = \!\! \lim_{t \rightarrow + \infty} \! \left\| \mathbf{x}_{i}(t) \! - \! \mathbf{x}_{j} (t) \! + \! \boldsymbol{\delta}_{i j}(t) \right\|_{2} \rightarrow 0, \quad \!\! \forall i \in \mathcal{N}
    \end{equation*}
	\item[~~$ii)$] Formation resilience: design fixed controller gains that guarantee asymptotic stability of the switched system~\eqref{eq:ClosedLoopSwithcErrorDynamics} under arbitrary switching \eqref{eq:SwitchingSignal}, \textit{i.e.}, ensure resilience to communication topology changes.
\end{itemize}


\subsection{Supporting Results from Robust, Nonlinear and switched Control}

Kharitonov's theorem, stated in the following, gives a significant result on the stability of interval plants \cite{Bhattacharyya_1995_Book}. It reduces checking infinitely many possible models under parameter uncertainty to a finite stability check.


\begin{lemma}[Theorem 5.1 \cite{Bhattacharyya_1995_Book}]\label{lem:KharitonovTheorem} 
	Consider $\mathcal{I}(s)$ a set of real interval family of polynomials of the form
	\begin{equation}\label{eq:IntervalCharacteristicPolynomial}
		P(s) \! = \!\! \sum\nolimits_{k = 0}^{m} \sigma_{k} s^{k} \! = \! \sigma_{0} \! + \! \sigma_{1} s \! + \cdots + \! \sigma_{m-1} s^{m-1} \! + \! \sigma_{m} s^{m}
	\end{equation}
	 \noindent where each coefficient lies in the interval $\sigma_{i} \in \left[ \underline{\sigma}_i, \overline{\sigma}_i \right] \subset \mathbb{R}$, $i = 1, 2, \dots, m$, with $0 \notin \left[\underline{\sigma}_i, \overline{\sigma}_i \right]$.
	 Then, every polynomial in $\mathcal{I}(s)$ is Hurwitz if and only if the following four extreme polynomials are Hurwitz
	 \begin{equation}
		 \begin{aligned}
			& \mathcal{K}_{1}(s) \! = \! \underline{\sigma}_{0} \! + \! \underline{\sigma}_{1} s \! + \! \overline{\sigma}_{2} s^{2} \! + \! \overline{\sigma}_{3} s^{3} \! + \! \underline{\sigma}_{4} s^{4} \! + \! \underline{\sigma}_{5} s^{5} \! + \! \cdots \\
			& \mathcal{K}_{2}(s) \! = \! \underline{\sigma}_{0} \! + \! \overline{\sigma}_{1} s \! + \! \overline{\sigma}_{2} s^{2} \! + \! \underline{\sigma}_{3} s^{3} \! + \! \underline{\sigma}_{4} s^{4} \! + \! \overline{\sigma}_{5} s^{5} \! + \! \cdots \\
			& \mathcal{K}_{3}(s) \! = \! \overline{\sigma}_{0} \! + \! \overline{\sigma}_{1} s \! + \! \underline{\sigma}_{2} s^{2} \! + \! \underline{\sigma}_{3} s^{3} \! + \! \overline{\sigma}_{4} s^{4} \! + \! \overline{\sigma}_{5} s^{5} \! + \! \cdots \\
			& \mathcal{K}_{4}(s) \! = \! \overline{\sigma}_{0} \! + \! \underline{\sigma}_{1} s \! + \! \underline{\sigma}_{2} s^{2} \! + \! \overline{\sigma}_{3} s^{3} \! + \! \overline{\sigma}_{4} s^{4} \! + \! \underline{\sigma}_{5} s^{5} \! + \! \cdots
		 \end{aligned}
	 \end{equation}
\end{lemma}

The following is useful in reducing the number of tests required to determine whether a polynomial is Hurwitz stable.

\begin{lemma}[Liénard-Chipart Criterion \cite{Gantmacher_2009_Book}]\label{lem:LienardChipartLemma}
    A given real polynomial in \eqref{eq:IntervalCharacteristicPolynomial} with an associated Hurwitz matrix $H$
    %
    %
    \begin{equation}
        H = \arraycolsep=4pt\def\arraystretch{0.8} \begin{bmatrix}
            \sigma_{m-1} & \sigma_{m-3} & \sigma_{m-5}  & \ldots &  0           \\ 
            \sigma_{m}   & \sigma_{m-2} & \sigma_{m-4}  & \ldots &  0           \\ 
            0            & \sigma_{m-1} & \sigma_{m-3}  & \ldots &  0           \\ 
            0            & \sigma_{m}   & \sigma_{m-2}  & \ldots &  0           \\ 
            \vdots       & \vdots       & \vdots        & \ddots &  \vdots      \\ %
            0            & 0            & 0             & \ldots &  \sigma_{0}  \\ 
        \end{bmatrix}
    \end{equation}
    \noindent is Hurwitz stable if and only if
    \begin{align}
        (1) & \quad \sigma_{k} > 0, \, k = 0, 1, \dots, m \nonumber \\
        (2) & \quad \Delta_{2k+1}(H) > 0, \, k = 0, 1, \dots, \ceil{\nicefrac{m}{2}} + 1 \nonumber 
    \end{align}
    \noindent where $\Delta_{i}(H)$ is the $i$-th leading principal minor of $H$.
\end{lemma}
The following results are instrumental to proof stability under arbitrally fast switching:
\begin{lemma}[Proposition~2.9~\cite{Liberzon:BOOK:2003}]\label{lem:Switched}
Let $\dot{\mathbf{x}}(t) = \mathbb{E}(\gamma)\mathbf{x}(t)$, where $\mathbf{x}(t)\in\mathbb{R}^m,\gamma:[0,\infty)\rightarrow \Gamma_l\subset \mathbb{N}$. If 
$\mathbb{E}(\gamma)$ is a compact set of upper-triangular Hurwitz matrices, then the switched linear system is \ac{GUAS}.
\end{lemma}
\begin{lemma}[Theorem~1~\cite{Matni:ACC:2011}]\label{lem:SwitchedBlock}
A switched linear system \eqref{eq:ClosedLoopSwithcErrorDynamics} is \ac{GUAS} under
a set of piecewise constant switching signals, if and only if each block diagonal subsystem is GUAS under the same switching. 
\end{lemma}
\begin{lemma}
[Theorem~3.1.~\cite{ShortenITAC2003}]\label{lem:product} A necessary and sufficient condition for the existence of a \ac{CQLF} for two linear time invariant systems $\dot{\mathbf{x}}(t) = \mathbf{A}_{1} \mathbf{x}(t)$ and $\dot{\mathbf{x}}(t) = \mathbf{A}_2 \mathbf{x}(t)$, where $\mathbf{A}_1, \mathbf{A}_2$ are companion matrices, is that $\mathbf{A}_1$ and $\mathbf{A}_2$ are Hurwitz and the matrix product $\mathbf{A}_1 \mathbf{A}_2$ does not have negative real eigenvalues.
\end{lemma}
\begin{lemma}[Matrix Determinant Lemma - Thm.~18.1.1 {\cite{harville_1997_Book}}] 
	\label{lem:matrix_det}
	Let $\mathbf{X} \in \mathbb{C}^{m\times m}$ be a square matrix, $\mathbf{u}, \mathbf{v} \in \mathbb{C}^m$ column vectors, then
	\begin{equation}
		\label{eq:mdl_general}
		\det(\mathbf{X} + \mathbf{u}\mathbf{v}^\top) = \det(\mathbf{X}) + \mathbf{v}^\top \operatorname{adj}(\mathbf{X})\mathbf{u},
	\end{equation}
	\begin{equation}
		\label{eq:mdl_inv}
		\det(\mathbf{X} + \mathbf{u}\mathbf{v}^\top) = \det(\mathbf{X})\big(1 + \mathbf{v}^\top \mathbf{X}^{-1}\mathbf{u}\big).
	\end{equation}
	%
	\noindent where \eqref{eq:mdl_inv} holds if $\exists\,\mathbf{X}^{-1}$, i.e., $\mathbf{X}$ is nonsingular.
\end{lemma}
\begin{lemma}[Circle Criterion - Thms.~7.1-7.2 {\cite{khalil_2002_Book}}]
	\label{lem:circle_criterion}
	Consider the scalar negative feedback interconnection of a minimal LTI realization $\dot{\mathbf{z}} = \mathbf{A}\mathbf{z} + \mathbf{B}u$, $y = \mathbf{C}\mathbf{z}$, with proper rational \ac{TF} $G(s) = \mathbf{C}(s\mathbf{I}_m - \mathbf{A})^{-1}\mathbf{B}$, and a memoryless, possibly time-varying nonlinearity $u = -f(t, y)$ satisfying the sector condition with $0 < \beta_{1} < \beta_{2}$ 
	\begin{equation}
		\label{eq:sector_cond}
		\big(f(t, y) - \beta_{1} y\big)\big(f(t, y) - \beta_{2} y\big) \leqslant 0, \quad \!\! \forall t \geqslant 0,\; \forall y \in \mathbb{R}.
	\end{equation}
	Let $\overline{\mathbb{D}}(\beta_{1}, \beta_{2}) \subset \mathbb{C}$ denote the closed disk centered on the real axis whose diameter is the interval $[-1/\beta_{1},\,-1/\beta_{2}]$. The origin $\mathbf{z} = \mathbf{0}$ is \ac{GUAS}, admitting a \ac{CQLF} $V(\mathbf{z}) = \mathbf{z}^\top\mathbf{P}\mathbf{z}$ with $\mathbf{P} = \mathbf{P}^\top > 0$, if the \ac{TF} 
	\begin{equation}
		\label{eq:cc_spr}
		Q(s) = \frac{1 + \beta_{1} G(s)}{1 + \beta_{2} G(s)}
	\end{equation}
	is \ac{SPR}, i.e., $Q(s)$ is analytic in $\operatorname{Re}(s) \geqslant 0$ and $\operatorname{Re}(Q(j\omega)) > 0 \,\,\, \forall \omega \in \mathbb{R}$. 
\end{lemma}

%% file: Contents/Sections/5_stability_analysis.tex


The core idea behind the proposed methodology is to represent the platoon switching topology as a model with parameter uncertainties. Robust and switching control techniques are then applied to ensure the stability under uncertain and arbritary switches. 
This approach addresses scenarios such as degraded \ac{CACC}, where the platoon can no longer utilize \ac{V2V} communication and must rely on estimates or its own measurements \cite{Abreu_2024_Articlea}. This situation can be alternatively modeled as a shift in topology from \ac{PFL} to \ac{PF}.


\subsection{Robust and resilient control}

    The following result concerning the platoon stability is foundational in the subsequent analysis.
    \begin{lemma}[Lemma 3.4 \cite{Lewis_2013_Book}]\label{lem:JordanDecomposition}
        Let $\lambda_{i}$ $\forall i \in \{1,2,\dots,n\}$, denote distinct or repeated eigenvalues of $\mathcal{H} = \mathcal{L} + \mathcal{P}$. The platoon error dynamics \eqref{eq:ClosedLoopFormationErrorDynamics} is asymptotically stable if and only if all the following matrices are Hurwitz
    	\begin{equation}
    		\widetilde{\mathbf{A}}_{c_{i}} = \mathbf{A} - \lambda_{i} \mathbf{B} \mathbf{k}^{\top}, \,\, \forall i \in \{1,2,\dots,n\}
    	\end{equation}
    \end{lemma}
    
    \begin{proof}%
        By computing a similarity transformation of $\widetilde{\mathbf{A}}$ in \eqref{eq:ClosedLoopFormationErrorDynamics}, with $\mathcal{S} \in \mathbb{R}^{n \times n}$ and $\exists \mathcal{S}^{-1} \in \mathbb{R}^{n \times n}$ such that
        \begin{align*}
            \widetilde{\mathbf{A}}_{c} &= \bigl( \mathcal{S} \! \otimes \! \mathbf{I}_{4} \bigr)^{-1} \bigl( \mathbf{I}_{n} \! \otimes \! \mathbf{A} - \mathcal{H} \! \otimes \! \mathbf{B} \mathbf{k}^{\top} \bigr) \bigl( \mathcal{S} \! \otimes \! \mathbf{I}_{4} \bigr) \nonumber \\
                                 &= \mathbf{I}_{n} \! \otimes \! \mathbf{A} - \left( \mathcal{S}^{-1} \mathcal{H} \mathcal{S} \right) \! \otimes \! \mathbf{B} \mathbf{k}^{\top} = \mathbf{I}_{n} \! \otimes \! \mathbf{A} - \mathbf{J} \! \otimes \! \mathbf{B} \mathbf{k}^{\top} \nonumber 
        \end{align*}
        \noindent where $\mathbf{J} = \mathcal{S}^{-1} \mathcal{H} \mathcal{S} = \operatorname{diag}\{ \mathbf{J}_{n_{1}}^{(\lambda_{1})}, \mathbf{J}_{n_{2}}^{(\lambda_{2})}, \dots, \mathbf{J}_{n_{k}}^{(\lambda_{k})} \}$, with $\mathbf{J}_{n_{i}}^{(\lambda_{i})} \in \mathbb{R}^{n_{i} \times n_{i}}$ a Jordan block with $\lambda_{i}$ on its main diagonal and $n_{1} + n_{2} + \cdots + n_{k} = n$. Given that the eigenvalues of a block diagonal matrix are the union of the eigenvalues of the diagonal blocks \cite{Lewis_2013_Book}, then $\widetilde{\mathbf{A}}_{c}$ is Hurwitz if and only if its block diagonal entries $\widetilde{\mathbf{A}}_{c_{i}} = \mathbf{A} - \lambda_{i} \mathbf{B} \mathbf{k}^{\top}$ are Hurwitz $\forall i \in \{1,2,\dots,n\} $.
    \end{proof}
	
    Note that the vehicle platoon internal stability is driven by
    \begin{equation}
        \widetilde{\mathbf{A}} = \mathbf{I}_{n} \otimes \mathbf{A} - \mathcal{H} \otimes \mathbf{B} \mathbf{k}^{\top}. \label{eq:ClosedLoopTransitionMatrix}
    \end{equation}
      Lem.~\eqref{lem:JordanDecomposition} unlocks some interesting possibilities regarding the evaluation of the stability of the platoon formation error dynamics in \eqref{eq:ClosedLoopFormationErrorDynamics}. To verify the internal stability of the platoon it suffices to verify the individual stability of each agent in it. This requires that all roots of the following characteristic equation have negative real parts
    \begin{equation}\label{eq:EquivalentCharEq}
        \Psi \! = \! \operatorname{det} \! \left( \! s \mathbf{I}_{4n} \! - \! \widetilde{\mathbf{A}} \! \right) \! = \! \prod_{i = 1}^{n} \! \operatorname{det} \bigl( s \mathbf{I}_{4} \! - \! \mathbf{A} \! + \! \lambda_{i} \mathbf{B} \mathbf{k}^{\top} \bigr) \! = \! \prod_{i = 1}^{n} \psi_{i}
    \end{equation}
    \begin{equation}\label{eq:CharEquationHomogKharitonov}
        \psi_{i} \! \triangleq \! s^{4} \! + \! \bigl( 1 \! + \! \lambda_{i} \kappa_{a} \bigr) \!  s^{3} \! + \! \bigl( \lambda_{i} \kappa_{v}  \bigr) s^{2} \! + \! \bigl( \lambda_{i} \kappa_{p}  \bigr) s \! + \! \lambda_{i} \kappa_{\phi}.
    \end{equation}
    Assuming that $\lambda_{i}$ is real and represents possible platoon topologies, alternating according to a switching signal in \eqref{eq:ClosedLoopSwithcErrorDynamics}, we can conservatively establish domain intervals for each $\lambda_{i}$. Then, if we let $\lambda_{i}$ be any given value within the range $\left[ \underline{\lambda}, \overline{\lambda} \right] \subset \mathbb{R}_{> 0}$ with $\underline{\lambda} < \overline{\lambda}$, Eq.~\eqref{eq:CharEquationHomogKharitonov} is transformed into an interval polynomial of the form
    \begin{equation}\label{eq:HomogIntegIntervalPolynomial}
        \psi \! = \! s^{4} \! + \! \underbrace{ \bigl( 1 \! + \! \lambda_{i} \kappa_{a} \bigr)  }_{ \sigma_{3}\left( \kappa_{a} \right) } \! s^{3} \! + \! \underbrace{ \bigl( \lambda_{i} \kappa_{v}  \bigr) }_{ \sigma_{2}\left( \kappa_{v} \right) }  \! s^{2} \! + \! \underbrace{ \bigl( \lambda_{i} \kappa_{p}  \bigr) }_{ \sigma_{1}\left( \kappa_{p} \right) } \! s \! + \! \underbrace{ \lambda_{i} \kappa_{\phi}  }_{ \sigma_{0}\left( \kappa_{\phi} \right) }
    \end{equation}
    \noindent where its coefficients lie within the following intervals 
    %
        \begin{align}
            \sigma_{a} &= \sigma_{3}\!\left( \kappa_{a} \right) \in \bigl[ \underline{\sigma}_{a}, \overline{\sigma}_{a} \bigr] = \bigl[ \bigl( 1 \! + \! \underline{\lambda} \kappa_{a} \bigr) , \bigl( 1 \! + \! \overline{\lambda} \kappa_{a} \bigr)  \bigr], \label{eq:SigmaA} \\
            \sigma_{v} &= \sigma_{2}\!\left( \kappa_{v} \right) \in \bigl[ \underline{\sigma}_{v}, \overline{\sigma}_{v} \bigr] = \bigl[ \underline{\lambda}  \kappa_{v}, \overline{\lambda}  \kappa_{v} \bigr], \label{eq:SigmaVeloc} \\
            \sigma_{p} &= \sigma_{1}\!\left( \kappa_{p} \right) \in \bigl[ \underline{\sigma}_{p}, \overline{\sigma}_{p} \bigr] = \bigl[ \underline{\lambda}  \kappa_{p}, \overline{\lambda}  \kappa_{p} \bigr], \label{eq:SigmaPos} \\
            \sigma_{\phi} &= \sigma_{0}\!\left( \kappa_{\phi} \right) \in \bigl[ \underline{\sigma}_{\phi}, \overline{\sigma}_{\phi} \bigr] = \bigl[ \underline{\lambda}  \kappa_{\phi}, \overline{\lambda}  \kappa_{\phi} \bigr]. \label{eq:SigmaPhi}
        \end{align}
    %
    

    
    
    Building on the interval formulation above, we now establish controller gain conditions for topology switching, beginning with control objective~$i)$.
    

    \begin{theorem}[Internal Stabilizability]\label{thm:KharitonovRobustStability}
    Let be given $\underline{\lambda} < \overline{\lambda} \in \mathbb{R}_{>0}$ and assume that the eigenvalues of all $\mathcal{H} = \mathcal{L} + \mathcal{P}$ representing possible communication topologies belong to the range $[\underline{\lambda},~\overline{\lambda}]$. Then the homogeneous platoon system described in \eqref{eq:ClosedLoopFormationErrorDynamics}, controlled by the law in~\eqref{eq:DistribControlLaw}, will be internally stable if the control gains meet the following conditions:
        \begin{align}
            & \kappa_{\phi} > 0, \, \kappa_{p} > 0, \, \kappa_{a} > -\nicefrac{1}{\overline{\lambda}} \label{eq:TheoremConditionsPart1} \\
            & \kappa_{v} > \max_{j \in \{1,\dots,4\}} \kappa_{v_{j}} \label{eq:TheoremConditionsPart2Compact} 
        \end{align}
        %
        \begin{equation*}
            \begin{array}{cc}
                \kappa_{v_{1}} \triangleq \frac{\underline{\lambda} (\kappa_{p})^{2} + \kappa_{\phi} \left( 1 + \overline{\lambda} \kappa_{a} \right)^{2} }{ \overline{\lambda} \left( 1 + \overline{\lambda} \kappa_{a} \right) \kappa_{p} } , & \kappa_{v_{2}} \triangleq \frac{\kappa_{p}^{2} + \underline{\lambda} \overline{\lambda}^{-2}\kappa_{\phi} \left( 1 + \underline{\lambda} \kappa_{a} \right)^{2} }{ \left( 1 + \underline{\lambda} \kappa_{a} \right) \kappa_{p} } , \\
                \kappa_{v_{3}} \triangleq \frac{\overline{\lambda} \kappa_{p}^{2} + \kappa_{\phi} \left( 1 + \underline{\lambda} \kappa_{a} \right)^{2} }{ \underline{\lambda} \left( 1 + \underline{\lambda} \kappa_{a} \right) \kappa_{p} } , & \kappa_{v_{4}} \triangleq \frac{\kappa_{p}^{2} + \overline{\lambda} \underline{\lambda}^{-2} \kappa_{\phi} \left( 1 + \overline{\lambda} \kappa_{a} \right)^{2} }{ \left( 1 + \overline{\lambda} \kappa_{a} \right) \kappa_{p} } .
            \end{array}
        \end{equation*}
        %
        %
        
    \end{theorem}
    \begin{proof} Applying Lem.~\ref{lem:KharitonovTheorem} on the interval polynomial 
        \begin{equation}\tag{\ref{eq:HomogIntegIntervalPolynomial}}  
            \psi(s, \sigma) = s^{4}  + \sigma_{a} s^{3} + \sigma_{v} s^{2} + \sigma_{p} s + \sigma_{\phi}
        \end{equation}
        \noindent yields the following four Kharitonov polynomials 
        \begin{align}
            \mathcal{K}_{1}(s) &= s^{4} + \overline{\sigma}_{a} s^{3} + \overline{\sigma}_{v} s^{2} + \underline{\sigma}_{p} s + \underline{\sigma}_{\phi} \nonumber \\ 
            \mathcal{K}_{2}(s) &= s^{4} + \underline{\sigma}_{a} s^{3} + \overline{\sigma}_{v} s^{2} + \overline{\sigma}_{p} s + \underline{\sigma}_{\phi} \nonumber \\ 
            \mathcal{K}_{3}(s) &= s^{4} + \underline{\sigma}_{a} s^{3} + \underline{\sigma}_{v} s^{2} + \overline{\sigma}_{p} s + \overline{\sigma}_{\phi} \nonumber \\ 
            \mathcal{K}_{4}(s) &= s^{4} + \overline{\sigma}_{a} s^{3} + \underline{\sigma}_{v} s^{2} + \underline{\sigma}_{p} s + \overline{\sigma}_{\phi} \nonumber 
        \end{align}
        
        Then, the Hurwitz stability of each polynomial is verified by applying the conditions of Lem.~\ref{lem:LienardChipartLemma}, which consists of verifying the positiveness of each coefficient and that of $\Delta_{3}(H)$ of the Hurwitz matrix, since $k = \ceil{\nicefrac{m}{2}} + 1 = 3$, for a degree $m = 4$.
        %
        For the first polynomial 
        \begin{equation*}
            \mathcal{K}_{1}(s) \! = \! s^{4} \! + \! \left( \! 1 \! + \! \overline{\lambda} \kappa_{a} \right) \!  s^{3} \! + \! \left( \overline{\lambda} \kappa_{v}  \! \right) \! s^{2} \! + \! \left( \underline{\lambda} \kappa_{p} \! \right) \! s \! + \! \underline{\lambda} \kappa_{\phi} 
        \end{equation*}
        \noindent the conditions of Lem.~\ref{lem:LienardChipartLemma} requires that
        \begin{align}
            \underline{\sigma}_{\phi}, \underline{\sigma}_{p}, \overline{\sigma}_{v}, \overline{\sigma}_{a} > 0 &\implies \kappa_{\phi}, \kappa_{p}, \kappa_{v} > 0, \,\, \kappa_{a} > -1 / \overline{\lambda} \nonumber \\ 
            \Delta_{3} \bigl(H(\mathcal{K}_{1})\bigr) &= \overline{\sigma}_{a} \bigl( \underline{\sigma}_{p} \overline{\sigma}_{v} - \underline{\sigma}_{\phi} \overline{\sigma}_{a} \bigr) > \underline{\sigma}_{p}^{2} \label{eq:Khar_1_Cond_2_Det}
        \end{align}
        \noindent where condition \eqref{eq:Khar_1_Cond_2_Det} on the 3rd principal minor of the Hurwitz matrix of $\mathcal{K}_{1}$ implies that 
        \begin{equation*}
            \kappa_{v} \! > \! \kappa_{v_{1}} \! = \! \left( \!\underline{\lambda} (\kappa_{p})^{2} \! + \! \kappa_{\phi} \bigl( 1 \! + \! \overline{\lambda} \kappa_{a} \bigr)^{2} \right) \! / \left( 1 \! + \! \overline{\lambda} \kappa_{a} \right) \overline{\lambda} \kappa_{p} \nonumber 
        \end{equation*}
        %
        %
        Repeating this process for the remaining polynomials allows us to obtain the conditions $\kappa_{v_{2}}$, $\kappa_{v_{3}}$ and $\kappa_{v_{4}}$.
        For $\mathcal{K}_{2} \! = \! s^{4} \! + \! \left( \! 1 \! + \! \underline{\lambda} \kappa_{a} \right) \!  s^{3} \! + \! \left( \overline{\lambda} \kappa_{v}  \! \right) \! s^{2} \! + \! \left( \overline{\lambda} \kappa_{p}  \! \right) \! s \! + \! \underline{\lambda} \kappa_{\phi} $:
        %
        %
        %
        \begin{equation*}
            \underline{\sigma}_{\phi}, \overline{\sigma}_{p}, \overline{\sigma}_{v}, \underline{\sigma}_{a} > 0 \implies \kappa_{\phi}, \kappa_{p}, \kappa_{v} > 0, \,\, \kappa_{a} > -1 / \underline{\lambda} 
        \end{equation*}
        \noindent and $\Delta_{3} \bigl(H(\mathcal{K}_{2})\bigr) = \underline{\sigma}_{a} \bigl( \overline{\sigma}_{p} \overline{\sigma}_{v} - \underline{\sigma}_{\phi} \underline{\sigma}_{a} \bigr) > \overline{\sigma}_{p}^{2}$ results in
        \begin{equation*}
            \kappa_{v} \! > \! \kappa_{v_{2}} \! = \! \left( \!\kappa_{p}^{2} + \underline{\lambda} \overline{\lambda}^{-2}\kappa_{\phi} \bigl( 1 \! + \! \underline{\lambda} \kappa_{a} \bigr)^{2} \right) \! / \bigl( 1 \! + \! \underline{\lambda} \kappa_{a} \bigr) \kappa_{p} \nonumber 
        \end{equation*}
        %
        %
        For $\mathcal{K}_{3} \! = \! s^{4} \! + \! \left( \! 1 + \underline{\lambda} \kappa_{a} \right) \!  s^{3} \! + \! \left( \underline{\lambda} \kappa_{v}  \! \right) \! s^{2} \! + \! \left( \overline{\lambda} \kappa_{p}  \! \right) \! s \! + \! \overline{\lambda} \kappa_{\phi} $:
        %
        %
        %
        \begin{equation*}
            \overline{\sigma}_{\phi}, \overline{\sigma}_{p}, \underline{\sigma}_{v}, \underline{\sigma}_{a} > 0 \implies \kappa_{\phi}, \kappa_{p}, \kappa_{v} > 0, \,\, \kappa_{a} > -1 / \underline{\lambda} 
        \end{equation*}
        \noindent with $\Delta_{3} \bigl(H(\mathcal{K}_{3})\bigr) = \underline{\sigma}_{a} \bigl( \overline{\sigma}_{p} \underline{\sigma}_{v} - \overline{\sigma}_{\phi} \underline{\sigma}_{a} \bigr) > \overline{\sigma}_{p}^{2}$ leading to
        \begin{equation*}
            \kappa_{v} \! > \! \kappa_{v_{3}} \! =\! \left( \!\overline{\lambda} \kappa_{p}^{2} \! + \! \kappa_{\phi} \bigl( 1 \! + \! \underline{\lambda} \kappa_{a} \bigr)^{2} \right) \! / \underline{\lambda} \bigl( 1 \! + \! \underline{\lambda} \kappa_{a} \bigr) \kappa_{p} \nonumber 
        \end{equation*}
        %
        %
        For $\mathcal{K}_{4} \! = \! s^{4} \! + \! \left( \! 1 + \overline{\lambda} \kappa_{a} \right) \!  s^{3} \! + \! \left( \underline{\lambda} \kappa_{v}  \! \right) \! s^{2} \! + \! \left( \underline{\lambda} \kappa_{p}  \! \right) \! s \! + \! \overline{\lambda} \kappa_{\phi} $: 
        %
        %
        %
        \begin{equation*}
            \overline{\sigma}_{\phi}, \underline{\sigma}_{p}, \underline{\sigma}_{v}, \overline{\sigma}_{a} > 0 \implies \kappa_{\phi}, \kappa_{p}, \kappa_{v} > 0, \,\, \kappa_{a} > -1 / \overline{\lambda} 
        \end{equation*}
        \noindent and $\Delta_{3} \bigl(H(\mathcal{K}_{4})\bigr) = \overline{\sigma}_{a} \bigl( \underline{\sigma}_{p} \underline{\sigma}_{v} - \overline{\sigma}_{\phi} \overline{\sigma}_{a} \bigr) > \underline{\sigma}_{p}^{2}$ implying
        \begin{equation*}
            \kappa_{v} \! > \! \kappa_{v_{4}} \! = \! \left( \!\kappa_{p}^{2} \! + \! \overline{\lambda} \underline{\lambda}^{-2} \kappa_{\phi} \bigl( 1 \! + \! \overline{\lambda} \kappa_{a} \bigr)^{2} \right) / \bigl( 1 \! + \! \overline{\lambda} \kappa_{a} \bigr) \kappa_{p} \nonumber 
        \end{equation*}
        \noindent completing the conditions for $\kappa_{v_{j}}$, $j = 1,2,3,4$, in \eqref{eq:TheoremConditionsPart2Compact}.
    \end{proof}

     %
     The following result is useful for highlighting the advantages of the integral action in the proposed controller.
    
    \begin{corollary}[Internal Stabilizability without Zero Spacing Errors]\label{cor:KharitonovRobustStability}
        %
        %
     Let be given $\underline{\lambda} < \overline{\lambda} \in \mathbb{R}_{>0}$ and assume that the eigenvalues of all $\mathcal{H} = \mathcal{L} + \mathcal{P}$ representing possible communication topologies belong to the range $[\underline{\lambda},~\overline{\lambda}]$. 
    Then the platoon system described in \eqref{eq:ClosedLoopFormationErrorDynamics}, controlled by the law in~\eqref{eq:DistribControlLaw} with $\kappa_{\phi} = 0$, will be internally stable if the control gains meet the following conditions
        %
        %
        \begin{align}
            & \kappa_{p} > 0, \, \kappa_{a} > -\nicefrac{1}{\overline{\lambda}} \label{eq:CorollaryConditionsPart1} \\
            & \kappa_{v} > \max_{j \in \{1,\dots,4\}} \kappa_{v_{j}} \label{eq:CorollaryConditionsPart2Compact} 
        \end{align}
        %
        %
		%
		\begin{alignat}{2}
			& \kappa_{v_{1}} \!\! \triangleq \!\underline{\lambda} \kappa_{p} / \overline{\lambda} \! \left( \! 1 \! + \! \overline{\lambda} \kappa_{a} \! \right) \!, &\quad
			& \kappa_{v_{2}} \!\! \triangleq \!\overline{\lambda} \kappa_{p} / \underline{\lambda} \! \left( \! 1 \! + \! \underline{\lambda} \kappa_{a} \! \right) \!, \label{eq:CorollaryKv13} \\
			& \kappa_{v_{3}} \!\! \triangleq \!\kappa_{p} / \! \left( 1 \! + \! \underline{\lambda} \kappa_{a} \right) \!, &\quad
			& \kappa_{v_{4}} \!\! \triangleq \!\kappa_{p} / \! \left( 1 \! + \! \overline{\lambda} \kappa_{a} \right) \!. \label{eq:CorollaryKv24}
		\end{alignat}
    \end{corollary}
    \begin{proof}
        The proof is straightforward and follows the steps of Thm. \ref{thm:KharitonovRobustStability}. First, the characteristic equation when $\kappa_{\phi} = 0$ is
        \begin{equation*}
            \overline{\psi}_{i} = \frac{\psi_{i}}{s} \biggr\rvert_{\kappa_{\phi}=0} \!\!\!\!\!\! = \! s^{3} \! + \! \left(1 \! + \! \lambda_{i} \kappa_{a} \right) s^{2} + \left(\lambda_{i} \kappa_{v}  \right) s \! + \! \lambda_{i} \kappa_{p}  \!\!,
	\end{equation*}
        \noindent leading to the interval polynomial 
        \begin{equation}\label{eq:KappaPhiHomogIntegIntervalPolynomial}
            \overline{\psi}(s, \sigma) = s^{3} + \sigma_{a} s^{2} + \sigma_{v} s + \sigma_{p}
        \end{equation}
        \noindent and the corresponding Kharitonov polynomials 
		\begin{alignat*}{2}
			\mathcal{K}_{1}(s) \! &= \! s^{3} \! + \! \overline{\sigma}_{a} s^{2} \! + \! \overline{\sigma}_{v} s \! + \! \underline{\sigma}_{p}, &\quad \!\!
			\mathcal{K}_{2}(s) \! &= \! s^{3} \! + \! \underline{\sigma}_{a} s^{2} \! + \! \overline{\sigma}_{v} s \! + \! \overline{\sigma}_{p}, \\
			\mathcal{K}_{3}(s) \! &= \! s^{3} \! + \! \underline{\sigma}_{a} s^{2} \! + \! \overline{\sigma}_{v} s \! + \! \overline{\sigma}_{p}, &\quad \!\!
			\mathcal{K}_{4}(s) \! &= \! s^{3} \! + \! \overline{\sigma}_{a} s^{2} \! + \! \underline{\sigma}_{v} s \! + \! \underline{\sigma}_{p}.
		\end{alignat*}
        From Thm.~\ref{thm:KharitonovRobustStability}, the general conditions to be tested on each polynomial simplifies to \eqref{eq:KharitonovConditions}
        \begin{equation}\label{eq:KharitonovConditions}
            \begin{cases}
                \sigma_{\phi}, \sigma_{p}, \sigma_{v}, \sigma_{a} \! > \! 0 & \\
                \sigma_{v} \! > \! \left( \sigma_{p}^{2} + \sigma_{\phi} \sigma_{a}^{2} \right) / \sigma_{p}\sigma_{a} & 
            \end{cases} \!\!\!\!
             \overset{\kappa_{\phi} = 0}{\implies} \begin{cases}
                        \sigma_{p}, \sigma_{v}, \sigma_{a} \! > \! 0 & \\
                        \sigma_{v} \! > \! \sigma_{p} / \sigma_{a} & 
                    \end{cases}
        \end{equation}
        
        Applying these conditions on the four Kharitonov polynomials above, yields the thresholds in \eqref{eq:CorollaryKv13}-\eqref{eq:CorollaryKv24}, respectively. Which is equivalent to setting $\kappa_{\phi} = 0$ in $\kappa_{v_{j}}$, $j = 1,2,3,4$ in Thm.~\ref{thm:KharitonovRobustStability}.
    \end{proof}
	%
	%
	Having addressed control objective~$i)$, we now turn to control objective~$ii)$.

\begin{theorem}[Formation Resilience under Communication Disruptions]\label{thm:resilience}
	Consider the switched platoon error dynamics~\eqref{eq:ClosedLoopSwithcErrorDynamics} under switching signal $\gamma(t)$~\eqref{eq:SwitchingSignal}, where each mode $\gamma \! \in \! \Gamma_l$ has a graph matrix $\mathcal{H}(\gamma)$ with real eigenvalues in $[\underline{\lambda}, \overline{\lambda}] \! \subset \! \mathbb{R}_{>0}$. Let $\mathbf{k}^\top \!\!\! = \! [\kappa_\phi\;\kappa_p\;\kappa_v\;\kappa_a]$ satisfy Thm.~\ref{thm:KharitonovRobustStability}, and define the companion matrix $\mathbf{A}_{\lambda} \! \triangleq \! \mathbf{A} \! - \! \lambda\mathbf{B}\mathbf{k}^\top$ along with 
	\begin{align}
		G(s) &\!=\! \mathbf{k}^\top \! (s\mathbf{I}_4 \!-\! \mathbf{A})^{-1}\mathbf{B}
		\!=\! \frac{\kappa_a s^3 + \kappa_v s^2 + \kappa_p s + \kappa_\phi}{s^3(s+1)}, \label{eq:open_loop_G} \\
		Q(s) &\!\triangleq\! \frac{\psi_{\underline{\lambda}}(s)}{\psi_{\overline{\lambda}}(s)}
		= \frac{1 + \underline{\lambda} G(s)}{1 + \overline{\lambda} G(s)}. \label{eq:SPR_Q}
	\end{align}
	If $Q(s)$ is \ac{SPR} (i.e., $\operatorname{Re}\!\big(Q(j\omega)\big) > 0$, $\forall\omega \in \mathbb{R}$), or equivalently, if the Nyquist plot of $G(j\omega)$ ($\omega \in \mathbb{R}\setminus\{0\}$) lies strictly outside the closed disk $\overline{\mathbb{D}}(\underline{\lambda}, \overline{\lambda}) \subset \mathbb{C}$ with center $c_{\overline{\mathbb{D}}} = -(\underline{\lambda}^{-1}+\overline{\lambda}^{-1})/2$ and radius $r_{\overline{\mathbb{D}}} = (\underline{\lambda}^{-1}-\overline{\lambda}^{-1})/2$, then $\mathbf{A}_{\underline{\lambda}}\mathbf{A}_{\overline{\lambda}}$ has no negative real eigenvalues and~\eqref{eq:ClosedLoopSwithcErrorDynamics} is \ac{GUAS} under arbitrary switching.
\end{theorem}

\begin{proof}
	The proof comprises three steps: $i)$~simultaneous block-triangularization of the switched network dynamics, $ii)$~frequency-domain verification of the extreme-pair $(\mathbf{A}_{\underline{\lambda}},\mathbf{A}_{\overline{\lambda}})$ eigenvalue condition, and $iii)$~convex extension of a \ac{CQLF} across $[\underline{\lambda},\overline{\lambda}]$.
	
	$i)$ Simultaneous Block-Triangularization:
	In any directed look-ahead topology, such as $r$PF(L), each follower $i \in \mathcal{N}$ receives state information only from predecessors $j < i$ and, when pinned, the leader ($j=0$). Thus, for every $\gamma \in \Gamma_l$, $\mathcal{A}(\gamma)$ is strictly lower-triangular ($a_{ij}(\gamma)=0$ for $j \geqslant i$), and $\mathcal{H}(\gamma) = \mathcal{D}(\gamma) - \mathcal{A}(\gamma) + \mathcal{P}(\gamma)$ is lower-triangular with eigenvalues given by its diagonal entries $\lambda_i(\gamma) = d_i(\gamma) + p_i(\gamma) \in [\underline{\lambda},\overline{\lambda}]$.
	
	Let $\mathcal{S}_n \in \mathbb{R}^{n\times n}$ be the anti-diagonal exchange permutation matrix with $[\mathcal{S}_n]_{i,n+1-i} = 1$, satisfying $\mathcal{S}_n = \mathcal{S}_n^\top = \mathcal{S}_n^{-1}$ (Lem.~\ref{lem:JordanDecomposition}). Applying the topology-independent orthogonal similarity transformation $\mathbf{T} \triangleq \mathcal{S}_n \otimes \mathbf{I}_4$ to~\eqref{eq:ClosedLoopSwithcErrorDynamics}, the transformed error vector $\underline{\boldsymbol{\chi}}(t) = \mathbf{T}\tilde{\boldsymbol{\chi}}(t)$ obeys
	\begin{align}
		\dot{\underline{\boldsymbol{\chi}}}(t)
		&= \mathbf{T}\tilde{\mathbf{A}}(\gamma(t))\mathbf{T}^\top \underline{\boldsymbol{\chi}}(t) \nonumber \\
		&= \Big(\mathbf{I}_n \otimes \mathbf{A} - \big(\mathcal{S}_n\mathcal{H}(\gamma(t))\mathcal{S}_n\big)\otimes \mathbf{B}\mathbf{k}^\top\Big)\underline{\boldsymbol{\chi}}(t). \label{eq:transformed_switched}
	\end{align}
	Since every $\mathcal{H}(\gamma)$ is lower-triangular, $\mathcal{S}_n\mathcal{H}(\gamma)\mathcal{S}_n$ is upper-triangular for all $\gamma \in \Gamma_l$, rendering $\mathbf{T}\tilde{\mathbf{A}}(\gamma)\mathbf{T}^\top$ simultaneously block upper-triangular in a fixed basis with $4\times 4$ companion diagonal blocks $\mathbf{A}_c(\lambda) = \mathbf{A} - \lambda\mathbf{B}\mathbf{k}^\top, \, \lambda = \lambda_i(\gamma) \in [\underline{\lambda},\overline{\lambda}]$.
	
	Because $\mathbf{T}$ is constant and orthogonal, Lems.~\ref{lem:Switched} and~\ref{lem:SwitchedBlock} imply that~\eqref{eq:transformed_switched}, and hence~\eqref{eq:ClosedLoopSwithcErrorDynamics}, is \ac{GUAS} under arbitrary switching if and only if each $4\times 4$ diagonal subsystem $\dot{\mathbf{z}}(t) = \mathbf{A}_c(\lambda(t))\mathbf{z}(t)$, with $\lambda(t) \in [\underline{\lambda},\overline{\lambda}]$, is \ac{GUAS}.

	$ii)$ \textit{Absence of Negative Real Eigenvalues of $\mathbf{A}_{\underline{\lambda}}\mathbf{A}_{\overline{\lambda}}$:}
	Define the extreme companion matrices $\mathbf{A}_{\underline{\lambda}} = \mathbf{A} - \underline{\lambda}\mathbf{B}\mathbf{k}^\top$ and $\mathbf{A}_{\overline{\lambda}} = \mathbf{A} - \overline{\lambda}\mathbf{B}\mathbf{k}^\top$, with characteristic polynomials $\psi_{\underline{\lambda}}(s) = \det(s\mathbf{I}_4 - \mathbf{A}_{\underline{\lambda}})$ and $\psi_{\overline{\lambda}}(s) = \det(s\mathbf{I}_4 - \mathbf{A}_{\overline{\lambda}})$ as in~\eqref{eq:CharEquationHomogKharitonov}. Because $\mathbf{k}$ satisfies Thm.~\ref{thm:KharitonovRobustStability}, both $\mathbf{A}_{\underline{\lambda}}$ and $\mathbf{A}_{\overline{\lambda}}$ are Hurwitz, ensuring $\psi_{\overline{\lambda}}(j\omega) \neq 0$ for all $\omega \in \mathbb{R}$.
	
	A scalar $\vartheta = -\omega^2 < 0$ ($\omega \in \mathbb{R}\setminus\{0\}$) is a negative real eigenvalue of $\mathbf{A}_{\underline{\lambda}}\mathbf{A}_{\overline{\lambda}}$ if and only if
	\begin{equation}
		\label{eq:EigenvalueCondition}
		\det(-\omega^2\mathbf{I}_4 \! - \! \mathbf{A}_{\underline{\lambda}}\mathbf{A}_{\overline{\lambda}})
		\! = \! (-1)^{4} \det(\omega^2\mathbf{I}_4 \! + \! \mathbf{A}_{\underline{\lambda}}\mathbf{A}_{\overline{\lambda}}) \! = \! 0.
	\end{equation}
	Evaluating at $s = j\omega$ ($\omega \in \mathbb{R}$) and using $\psi_{\overline{\lambda}}^{*}(j\omega) = \psi_{\overline{\lambda}}(-j\omega)$, we obtain
	\begin{align}
		\psi_{\underline{\lambda}}(j\omega) \psi_{\overline{\lambda}}^{*}(j\omega)
		\! &= \! \det(j\omega\mathbf{I}_4 - \mathbf{A}_{\underline{\lambda}})\det(-j\omega\mathbf{I}_4 - \mathbf{A}_{\overline{\lambda}}) \nonumber\\
		\! &= \! \det\! \Big( \! \omega^2\mathbf{I}_4 \! + \! \mathbf{A}_{\underline{\lambda}}\mathbf{A}_{\overline{\lambda}} \! + \! j\omega(\mathbf{A}_{\underline{\lambda}} \! - \! \mathbf{A}_{\overline{\lambda}}) \! \Big).
		\label{eq:det_product}
	\end{align}
	Observe that $\mathbf{A}_{\underline{\lambda}} - \mathbf{A}_{\overline{\lambda}} = (\overline{\lambda} - \underline{\lambda})\mathbf{B}\mathbf{k}^\top$ is a rank-one outer product. Applying~\eqref{eq:mdl_general} from Lem.~\ref{lem:matrix_det}, $\det(\mathbf{X} + \mathbf{u}\mathbf{v}^\top) = \det(\mathbf{X}) + \mathbf{v}^\top\operatorname{adj}(\mathbf{X})\mathbf{u}$, with $\mathbf{X}(\omega) = \omega^2\mathbf{I}_4 + \mathbf{A}_{\underline{\lambda}}\mathbf{A}_{\overline{\lambda}}$, $\mathbf{u} = j\omega(\overline{\lambda}-\underline{\lambda})\mathbf{B}$, and $\mathbf{v}^\top = \mathbf{k}^\top$, rewrites~\eqref{eq:det_product} as
	\begin{align}
		\psi_{\underline{\lambda}}(j\omega) \psi_{\overline{\lambda}}^{*}(j\omega)
		\! &= \! \det\!\big(\omega^2\mathbf{I}_4 \! + \! \mathbf{A}_{\underline{\lambda}}\mathbf{A}_{\overline{\lambda}}\big) \nonumber\\
		& \,\,\, + \! j\omega(\overline{\lambda} \! - \! \underline{\lambda})\,\mathbf{k}^\top \! \operatorname{adj}\!\big(\omega^2\mathbf{I}_4 \! + \!  \mathbf{A}_{\underline{\lambda}}\mathbf{A}_{\overline{\lambda}}\big)\mathbf{B}.
	\end{align}
	Since $\mathbf{X}(\omega)$, $\mathbf{B}$, $\mathbf{k}$, $\underline{\lambda}$, $\overline{\lambda}$, and $\omega$ are real, the first term is purely real and the second is purely imaginary. Taking the real part yields the frequency-domain identity for~\eqref{eq:EigenvalueCondition}:
	\begin{equation}
		\det\!\big(\omega^2\mathbf{I}_4 + \mathbf{A}_{\underline{\lambda}}\mathbf{A}_{\overline{\lambda}}\big)
		= \operatorname{Re}\!\Big(\psi_{\underline{\lambda}}(j\omega)\,\psi_{\overline{\lambda}}^{*}(j\omega)\Big). \label{eq:det_to_SPR}
	\end{equation}
	To form the \ac{TF} ratio in~\eqref{eq:SPR_Q}, we multiply and divide~\eqref{eq:det_to_SPR} by $|\psi_{\overline{\lambda}}(j\omega)|^{2} = \psi_{\overline{\lambda}}(j\omega) \psi_{\overline{\lambda}}^{*}(j\omega) > 0$ ($\forall \omega \in \mathbb{R}$), obtaining
	\begin{equation}
		\label{eq:det_to_SPR_Final}
		\det\!\big(\omega^2\mathbf{I}_4 + \mathbf{A}_{\underline{\lambda}}\mathbf{A}_{\overline{\lambda}}\big)
		= |\psi_{\overline{\lambda}}(j\omega)|^2\,\operatorname{Re}\!\left(\frac{\psi_{\underline{\lambda}}(j\omega)}{\psi_{\overline{\lambda}}(j\omega)}\right). 
	\end{equation}
	Hence, $\det\!\big(\omega^2\mathbf{I}_4 + \mathbf{A}_{\underline{\lambda}}\mathbf{A}_{\overline{\lambda}}\big) > 0$ for all $\omega \in \mathbb{R}$ if and only if $\operatorname{Re}\!\big(\psi_{\underline{\lambda}}(j\omega)/\psi_{\overline{\lambda}}(j\omega)\big) > 0$ for all $\omega \in \mathbb{R}$.
	
	Next, to express~\eqref{eq:det_to_SPR_Final} in terms of $G(s)$, applying~\eqref{eq:mdl_inv} from Lem.~\ref{lem:matrix_det} to $\psi_{\lambda}(s)$ (for $s \notin \{0,-1\}$) gives
	\begin{align}
		\psi_{\lambda}(s) &= \det(s\mathbf{I}_4 - \mathbf{A} + \lambda \mathbf{B} \mathbf{k}^\top) \nonumber\\
		&= \det(s\mathbf{I}_4 - \mathbf{A})\big(1 + \lambda\,\mathbf{k}^\top(s\mathbf{I}_4 - \mathbf{A})^{-1}\mathbf{B}\big) \nonumber\\
		&= s^3(s+1)\big(1 + \lambda G(s)\big),
	\end{align}
	where $G(s) = (\kappa_a s^3 + \kappa_v s^2 + \kappa_p s + \kappa_\phi)/(s^3(s+1))$ is given by~\eqref{eq:open_loop_G}. Therefore, for $\omega \in \mathbb{R}\setminus\{0\}$,
	\begin{equation}
		Q(j\omega) = \frac{\psi_{\underline{\lambda}}(j\omega)}{\psi_{\overline{\lambda}}(j\omega)} = \frac{1 + \underline{\lambda} G(j\omega)}{1 + \overline{\lambda} G(j\omega)},
	\end{equation}
	and since $\mathbf{A}_{\overline{\lambda}}$ is Hurwitz, $Q(s)$ is proper and analytic in the closed right-half plane (with $Q(0) = \underline{\lambda}/\overline{\lambda} > 0$).
	
	Now let $z = x + jy \triangleq G(j\omega)$ for any $\omega \in \mathbb{R}\setminus\{0\}$. Multiplying the numerator and denominator of $Q(j\omega) = (1 + \underline{\lambda} z)/(1 + \overline{\lambda} z)$ by $(1 + \overline{\lambda} z^{*})$ recasts~\eqref{eq:det_to_SPR_Final} as
	\begin{equation}
		\label{eq:det_to_SPR_FinalModif}
		\det\!\big(\omega^2\mathbf{I}_4 \! + \! \mathbf{A}_{\underline{\lambda}}\mathbf{A}_{\overline{\lambda}}\big)
		\! = \! \frac{|\psi_{\overline{\lambda}}(j\omega)|^2}{|1 \! + \! \overline{\lambda} z|^2} \operatorname{Re}\!\big((1 \! + \underline{\lambda} z)(1 \! + \overline{\lambda} z^{*})\big). 
	\end{equation}
	Because $|\psi_{\overline{\lambda}}(j\omega)|^2 > 0$ and $|1 + \overline{\lambda} z|^2 > 0$ for all $\omega \in \mathbb{R}\setminus\{0\}$, verifying $\det\!\big(\omega^2\mathbf{I}_4 + \mathbf{A}_{\underline{\lambda}}\mathbf{A}_{\overline{\lambda}}\big) > 0$ reduces to
	\begin{align}
		\operatorname{Re}\!\big(Q(j\omega)\big) \! > \! 0 
		&\iff \operatorname{Re}\!\big((1 \! + \! \underline{\lambda} z)(1 \! + \! \overline{\lambda} z^{*})\big) \! > \! 0 \nonumber \\
		&\iff 1 \! + \! (\underline{\lambda} \! + \! \overline{\lambda}) x \! + \! \underline{\lambda}\overline{\lambda}(x^2 \! + \! y^2) \! > \! 0. \label{eq:Final_SPR}
	\end{align}
	Dividing by $\underline{\lambda}\overline{\lambda} > 0$ yields
	\begin{equation}
		x^2 + \left(\underline{\lambda}^{-1} + \overline{\lambda}^{-1}\right)x + y^2 + \left(\underline{\lambda}\overline{\lambda}\right)^{-1} > 0.
	\end{equation}
	Setting $a \triangleq \underline{\lambda}^{-1}$, $b \triangleq \overline{\lambda}^{-1}$ and completing the square in $x$,
	\begin{equation}
		\left(x + \frac{a + b}{2}\right)^{\!2} + y^2
		> \left(\frac{a + b}{2}\right)^{\!2} - ab
		= \left(\frac{a - b}{2}\right)^{\!2}\!,
	\end{equation}
	which substitutes back to
	\begin{align}
		\left(x + \left(\underline{\lambda}^{-1} \! + \! \overline{\lambda}^{-1}\right) \! / 2 \right)^{\!2} + y^2
		&> \left(\left( \underline{\lambda}^{-1} \! - \! \overline{\lambda}^{-1} \right) \! / 2 \right)^{\!2}\!, \\
		\left(x - c_{\overline{\mathbb{D}}} \right)^{\!2} + y^2
		&> r_{\overline{\mathbb{D}}}^{2} \,.
	\end{align}
	This is the exact Cartesian equation for the strict exterior of the closed disk $\overline{\mathbb{D}}(\underline{\lambda}, \overline{\lambda})$ centered on the real axis at $c_{\overline{\mathbb{D}}} = -(\underline{\lambda}^{-1}+\overline{\lambda}^{-1})/2$ with radius $r_{\overline{\mathbb{D}}} = (\underline{\lambda}^{-1}-\overline{\lambda}^{-1})/2$ and real-axis diameter endpoints $-1/\underline{\lambda}$ and $-1/\overline{\lambda}$, matching the Circle Criterion condition in Lem.~\ref{lem:circle_criterion} that $G(j\omega)$ remain strictly outside $\overline{\mathbb{D}}(\underline{\lambda}, \overline{\lambda})$. Consequently, if $Q(s)$ is \ac{SPR} (\textit{i.e.}, $\operatorname{Re}\!\big(Q(j\omega)\big) > 0$ for all $\omega \in \mathbb{R}$), then $\det(\omega^2\mathbf{I}_4 + \mathbf{A}_{\underline{\lambda}}\mathbf{A}_{\overline{\lambda}}) > 0$ for all $\omega \in \mathbb{R}$, ensuring that $\mathbf{A}_{\underline{\lambda}}\mathbf{A}_{\overline{\lambda}}$ has no negative real eigenvalues.

	$iii)$ Extreme-Pair CQLF and Convexity Extension:
	Since $\mathbf{A}_{\underline{\lambda}}$ and $\mathbf{A}_{\overline{\lambda}}$ are Hurwitz companion matrices and $\mathbf{A}_{\underline{\lambda}}\mathbf{A}_{\overline{\lambda}}$ has no negative real eigenvalues, Lem.~\ref{lem:product} guarantees a matrix $\mathbf{P} = \mathbf{P}^\top > 0$ satisfying
	\begin{equation}
		\label{eq:extreme_lyap}
		\mathbf{A}_{\underline{\lambda}}^\top\mathbf{P} + \mathbf{P}\mathbf{A}_{\underline{\lambda}} < 0
		\quad\text{and}\quad
		\mathbf{A}_{\overline{\lambda}}^\top\mathbf{P} + \mathbf{P}\mathbf{A}_{\overline{\lambda}} < 0.
	\end{equation}
	Any $\lambda \in [\underline{\lambda},\overline{\lambda}]$ admits the convex representation $\lambda = \alpha\underline{\lambda} + (1-\alpha)\overline{\lambda}$, with $\alpha = (\overline{\lambda}-\lambda)/(\overline{\lambda}-\underline{\lambda}) \in [0,1]$ for $\underline{\lambda} < \overline{\lambda}$. Because $\mathbf{A}_c(\lambda)$ is affine in $\lambda$, $\mathbf{A}_c(\lambda) = \alpha\mathbf{A}_{\underline{\lambda}} + (1-\alpha)\mathbf{A}_{\overline{\lambda}}$, and taking the convex combination of~\eqref{eq:extreme_lyap} yields
	\begin{align}
		\mathbf{A}_c(\lambda)^\top\mathbf{P} \! + \! \mathbf{P}\mathbf{A}_c(\lambda)
		\! &= \! \alpha\!\left(\mathbf{A}_{\underline{\lambda}}^\top\mathbf{P} \! + \! \mathbf{P}\mathbf{A}_{\underline{\lambda}}\right) \nonumber\\
		&\quad + \! (1-\alpha)\!\left(\mathbf{A}_{\overline{\lambda}}^\top\mathbf{P} \! + \! \mathbf{P}\mathbf{A}_{\overline{\lambda}}\right) \! < \! 0.
	\end{align}
	Hence, $V(\mathbf{z}) = \mathbf{z}^\top\mathbf{P}\mathbf{z}$ is a \ac{CQLF} for all diagonal modes $\mathbf{A}_c(\lambda_i(\gamma))$, ensuring that every diagonal subsystem in~\eqref{eq:transformed_switched} is \ac{GUAS} under arbitrary switching. By Lem.~\ref{lem:SwitchedBlock},~\eqref{eq:ClosedLoopSwithcErrorDynamics} is \ac{GUAS} under arbitrary switching among the directed topologies.
\end{proof}

\begin{corollary}[Integrator-Free Case]
	\label{cor:no_integrator}
	When $\kappa_\phi = 0$ (Cor.~\ref{cor:KharitonovRobustStability}), the stability conditions of Thm.~\ref{thm:resilience} hold directly for the reduced $3\times 3$ companion blocks $\overline{\mathbf{A}}_c(\lambda)$ with \ac{TF} $\overline{G}(s) = \frac{\kappa_a s^2 + \kappa_v s + \kappa_p}{s^2(s+1)}$.
\end{corollary}
\begin{proof}
	The result follows verbatim from the proof of Thm.~\ref{thm:resilience}, since for $m = 3$, the $\det(-\omega^2\mathbf{I}_3 - \overline{\mathbf{A}}_{\underline{\lambda}}\overline{\mathbf{A}}_{\overline{\lambda}})$ vanishes $\iff$ $\det(\omega^2\mathbf{I}_3 + \overline{\mathbf{A}}_{\underline{\lambda}}\overline{\mathbf{A}}_{\overline{\lambda}}) = 0$.
\end{proof}
%
%
In summary, designing the controller gains via Thm.~\ref{thm:KharitonovRobustStability} or Cor.~\ref{cor:KharitonovRobustStability} satisfies control objective~$i)$; subsequently verifying the resulting gains with Thm.~\ref{thm:resilience} or Cor.~\ref{cor:no_integrator} over all admissible topology switches guarantees control objective~$ii)$.

%% file: Contents/Sections/6_results_analysis.tex

This section presents realistic simulations validating Thm.~\ref{thm:KharitonovRobustStability} and Cor.~\ref{cor:KharitonovRobustStability} in conjunction with Thm.~\ref{thm:resilience} and Cor.~\ref{cor:no_integrator}. We consider a ten-vehicle platoon traveling along a road and communicating over a \ac{V2V} network.

\subsection{Simulations Setup}

The homogeneous platoon comprises one leader and nine followers modeled as \emph{Audi-A2} vehicles in \emph{CARLA}, an open-source, high-fidelity simulator for autonomous vehicle control~\cite{Dosovitskiy_2017_InProceedings}. The experiments are conducted on the \emph{Town06} map (Fig.~\ref{fig:carla_simulator}), where road-slope and wind-gust disturbances are emulated as external forces applied to each vehicle's center of mass. Tab.~\ref{tab:KharitonovVehicleParameters} lists the nominal parameters used to cancel each vehicle's nonlinear longitudinal dynamics, the symbol~$\approx$ denotes approximate values intentionally used to introduce parametric mismatch and imperfect cancellation.

\begin{table}[htb]
	\centering
	\caption{Audi-A2 nominal parameter values in CARLA.}
	\begin{tabular}{ccc|ccc}
	\toprule \multicolumn{2}{c}{Nominal} & Unit & \multicolumn{2}{c}{Nominal} & Unit \\ \midrule
		$m$ 	& $995$   			& $\si{\kg}$  & $r$ 	   	& $0.33$    		& $\si{\m}$ \\
		$\zeta$ & $\approx 0.22$    & $\si{\s}$   & $c$ 	   	& $\approx 0.83$    & $-$ \\
		$\eta$ 	& $\approx 90.0$    & $\%$        & $\rho$  	& $1.23$    		& $\si{\kg/\m^{3}}$ \\
		$\mu$ 	& $\approx 0.01$  	& $-$         & $g$         & $9.81$    		& $\si{\m/\s^{2}}$ \\ \bottomrule 
	\end{tabular}
	\label{tab:KharitonovVehicleParameters}
\end{table}


A fixed inter-vehicle spacing policy of $d_{i,i-1} = \SI{10}{\m}$ is adopted. The platoon starts in steady-state with positions $p_{i}(0) = -i \cdot d_{i,i-1}$, constant velocity $v_{i}(0) = \SI{15}{\m/\s}$, and zero acceleration $a_{i}(0) = \SI{0}{\m/\s^{2}}$ for the leader and all followers. Disturbances in the leader's acceleration, road slope, and wind speed are modeled by~\eqref{eq:DistLeaderAcc}--\eqref{eq:DistWindSpeed}:
\begin{equation}\label{eq:DistLeaderAcc}
    u_{0}(t) \! = \!
	\begin{cases}
		\SI{1}{\nicefrac{\m}{\s^2}}, & \SI{20}{\s} \leqslant \! t \! \leqslant \SI{25}{\s} \\
		\SI{0}{\nicefrac{\m}{\s^2}}, & \text{otherwise}
	\end{cases}
\end{equation}
\begin{equation}\label{eq:DistRoadSlope}
    \theta_{0}(t) = \begin{cases}
		\SI{10}{\degree}, & p_{0}(t) \! \geqslant \! \SI{886}{\m}\\ 
		\SI{0}{\degree}, & \text{otherwise}
	\end{cases}
\end{equation}
\begin{equation}\label{eq:DistWindSpeed}
    v_{w}(t) = \begin{cases}
		-\SI{25}{\nicefrac{\m}{\s}}, & t \! \geqslant \! \SI{80}{\s} \\
		\SI{0}{\nicefrac{\m}{\s}}, & \text{otherwise}
	\end{cases}
\end{equation}
\noindent where the road slope $\theta_{i}(t)$ affects the leader after approximately $\SI{50}{\s}$ of simulation and each follower sequentially as it crosses the $\SI{886}{\m}$ mark.

\subsection{Communication Topology Switching}

\begin{figure}[htb]
	\centering
	\includegraphics[width=0.95\linewidth]{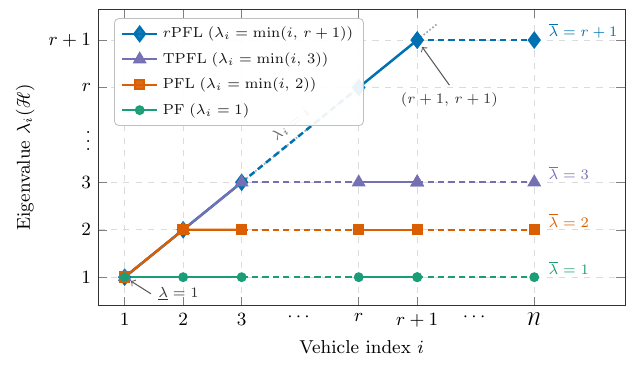}
	\caption{Topology eigenvalues of graph matrix $\mathcal{H} = \mathcal{L} + \mathcal{P}$ for PF, PFL, TPFL and $r$PFL.}
	\label{table:TopologyEigenvalues}
\end{figure}

This section presents a simulation of the communication topology transition: TPFL $\rightarrow$ PFL $\rightarrow$ PF, among the directed look-ahead topologies in Fig.~\ref{fig:Topologies}. According to the eigenvalue characterization of $\mathcal{H} = \mathcal{L} + \mathcal{P}$ illustrated in Fig.~\ref{table:TopologyEigenvalues}, the eigenvalues across these topologies span the interval $[\underline{\lambda}, \overline{\lambda}] = [1, 3]$, bounded by the minimum and maximum eigenvalues of the final (PF) and initial (TPFL) topologies, respectively.

Tab.~\ref{table:KharitonovControllerGains} lists the four controllers evaluated in the simulations, covering all combinations of integral action and stability: $\mathbf{k}_{1}$ (with integral action, stable), $\mathbf{k}_{2}$ (without integral action, stable), $\mathbf{k}_{3}$ (with integral action, unstable), and $\mathbf{k}_{4}$ (without integral action, unstable). Since the selected values of $\kappa_{p}$, $\kappa_{a}$, and (when present) $\kappa_{\phi}$ are strictly positive, conditions~\eqref{eq:TheoremConditionsPart1} and~\eqref{eq:CorollaryConditionsPart1} hold automatically; stability under Thm.~\ref{thm:KharitonovRobustStability} and Cor.~\ref{cor:KharitonovRobustStability} therefore reduces to checking $\kappa_{v}$ against~\eqref{eq:TheoremConditionsPart2Compact} and~\eqref{eq:CorollaryConditionsPart2Compact}, respectively. Tab.~\ref{table:CheckControllersKharitonov} summarizes this assessment using the thresholds $\kappa_{v_{1}}, \dots, \kappa_{v_{4}}$ computed for each $\mathbf{k}_{i}$ ($i \in \{1, 2, 3, 4\}$) over $[\underline{\lambda}, \overline{\lambda}] = [1, 3]$. 

\begin{table}[htb]
	\centering
	\caption{Controller gains for the topological switching.}
	\label{table:KharitonovControllerGains}
	\scalebox{1}{\begin{tabular}{c|c|cccc}
			\toprule
			Topology change & Controller & $\kappa_{\phi}$ & $\kappa_{p}$ & $\kappa_{v}$ & $\kappa_{a}$ \\
			\midrule
			\multirow{4}{*}{TPFL $\rightarrow$ TPF $\rightarrow$ PF} & $\mathbf{k}_{1} \! \in \! \mathbb{R}^{4}$ & 0.15 & 1.00 & \textbf{2.50} & 1.25 \\ 
			& $\mathbf{k}_{2} \! \in \! \mathbb{R}^{3}$ & -- & 0.50 & \textbf{1.50} & 1.15 \\
			& $\mathbf{k}_{3} \! \in \! \mathbb{R}^{4}$ & 0.15 & 1.00 & \textbf{0.15} & 1.25 \\
			& $\mathbf{k}_{4} \! \in \! \mathbb{R}^{3}$ & -- & 0.50 & \textbf{0.15} & 1.15 \\ 
			\bottomrule
	\end{tabular}}
\end{table}

\begin{table}[htb]
		\centering
		\caption{Controller gains under Thm.~\ref{thm:KharitonovRobustStability} and Cor.~\ref{cor:KharitonovRobustStability}. (\checkmark: satisfied; \xmark: violated).}
		\label{table:CheckControllersKharitonov}
		\scalebox{1}{\begin{tabular}{c|c|c|c|c|c|c|l}\toprule
				& $\kappa_{v}$ & $\kappa_{v_{1}}$ & $\kappa_{v_{2}}$ & $\kappa_{v_{3}}$ & $\kappa_{v_{4}}$ & \multicolumn{2}{c}{Thm.~\ref{thm:KharitonovRobustStability}/Cor.~\ref{cor:KharitonovRobustStability}} \\ \midrule
				$\mathbf{k}_{1}$ & \textbf{2.50} & 0.307 & 0.482 & 1.671 & \textbf{2.348} & $\kappa_{v} \! > \! \kappa_{v_{4}}$ & \checkmark \\
				$\mathbf{k}_{2}$ & \textbf{1.50} & 0.037 & 0.232 & \textbf{0.697} & 0.112 & $\kappa_{v} \! > \! \kappa_{v_{3}}$ & \checkmark \\
				$\mathbf{k}_{3}$ & \textbf{0.15} & 0.307 & 0.482 & 1.671 & \textbf{2.348} & $\boldsymbol{\kappa_{v} \! < \! \kappa_{v_{4}}}$ & \xmark \\
				$\mathbf{k}_{4}$ & \textbf{0.15} & 0.037 & 0.232 & \textbf{0.697} & 0.112 & $\boldsymbol{\kappa_{v} \! < \! \kappa_{v_{3}}}$ & \xmark \\ 
				\bottomrule
		\end{tabular}}
\end{table}

%
%

Tab.~\ref{tab:numerical_verification} presents the numerical verification of Thm.~\ref{thm:resilience} and Cor.~\ref{cor:no_integrator} for each controller. Controllers $\mathbf{k}_{1}$ and $\mathbf{k}_{2}$ satisfy Thm.~\ref{thm:resilience} and Cor.~\ref{cor:no_integrator}, respectively: in both cases, the extreme companion matrices are Hurwitz and $\min_{\omega \in \mathbb{R}} \operatorname{Re}\!\big(Q(j\omega)\big) > 0$, confirming that the \ac{TF} $Q(s)$ is \ac{SPR} and that the matrix product $\mathbf{A}_{\underline{\lambda}}\mathbf{A}_{\overline{\lambda}}$ (and its reduced $3\times 3$ counterpart $\overline{\mathbf{A}}_{\underline{\lambda}}\overline{\mathbf{A}}_{\overline{\lambda}}$ for $\mathbf{k}_{2}$) has no negative real eigenvalues. Conversely, although $\operatorname{Re}\!\big(Q(j\omega)\big) > 0$ along the imaginary axis for $\mathbf{k}_{3}$, the \ac{TF} $Q(s) = \psi_{\underline{\lambda}}(s)/\psi_{\overline{\lambda}}(s)$ is not \ac{SPR} because $\mathbf{A}_{\overline{\lambda}}$ is not Hurwitz, introducing right-half-plane poles. Finally, $\mathbf{k}_{4}$ violates Cor.~\ref{cor:no_integrator} because $\min_{\omega \in \mathbb{R}} \operatorname{Re}\!\big(Q(j\omega)\big) = -2.39 < 0$, corresponding to two negative real eigenvalues of $\overline{\mathbf{A}}_{\underline{\lambda}}\overline{\mathbf{A}}_{\overline{\lambda}}$.

\begin{figure*}[!t]
	\centering
	\subfloat[Controller {$\mathbf{k}_{1} = [0.15,\, 1.00,\, 2.50,\, 1.25]^{\top}$}.]{%
		\includegraphics[width=0.4\textwidth]{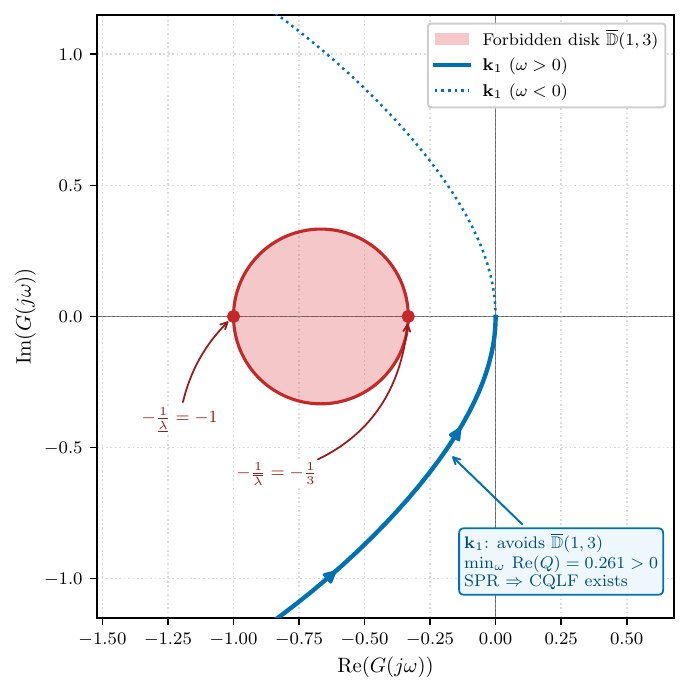}%
		\label{fig:circle_k1}%
	}\hfil
	\subfloat[Controller {$\mathbf{k}_{2} = [0.50,\, 1.50,\, 1.15]^{\top}$}.]{%
		\includegraphics[width=0.4\textwidth]{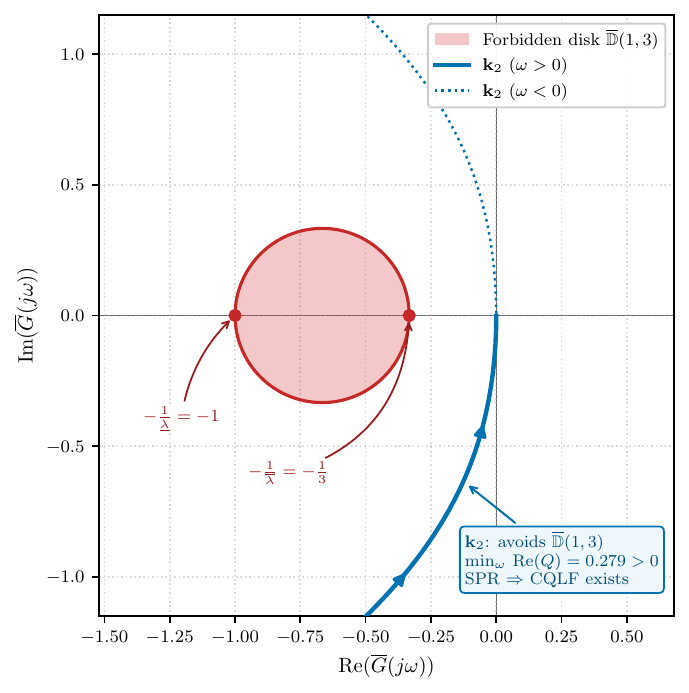}%
		\label{fig:circle_k2}%
	}\\
	\subfloat[Controller {$\mathbf{k}_{3} = [0.15,\, 1.00,\, 0.15,\, 1.25]^{\top}$}.]{%
		\includegraphics[width=0.4\textwidth]{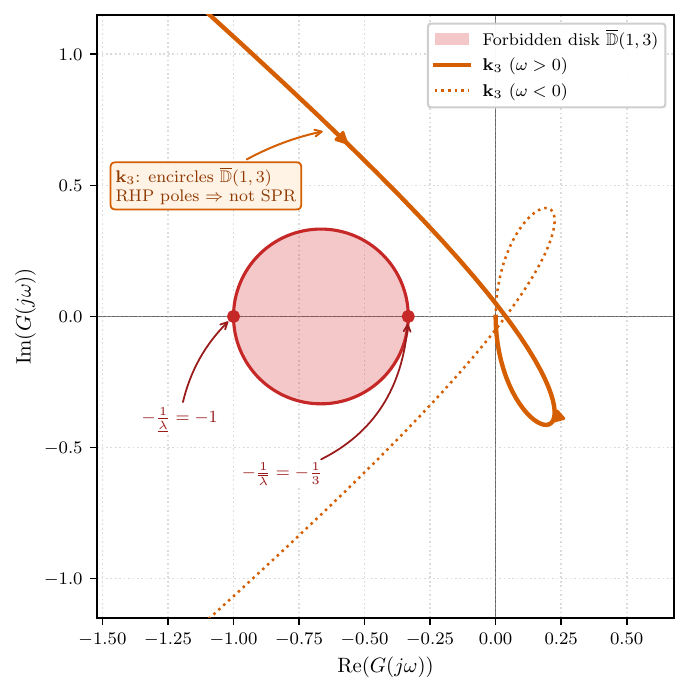}%
		\label{fig:circle_k3}%
	}\hfil
	\subfloat[Controller {$\mathbf{k}_{4} = [0.50,\, 0.15,\, 1.15]^{\top}$}.]{%
		\includegraphics[width=0.4\textwidth]{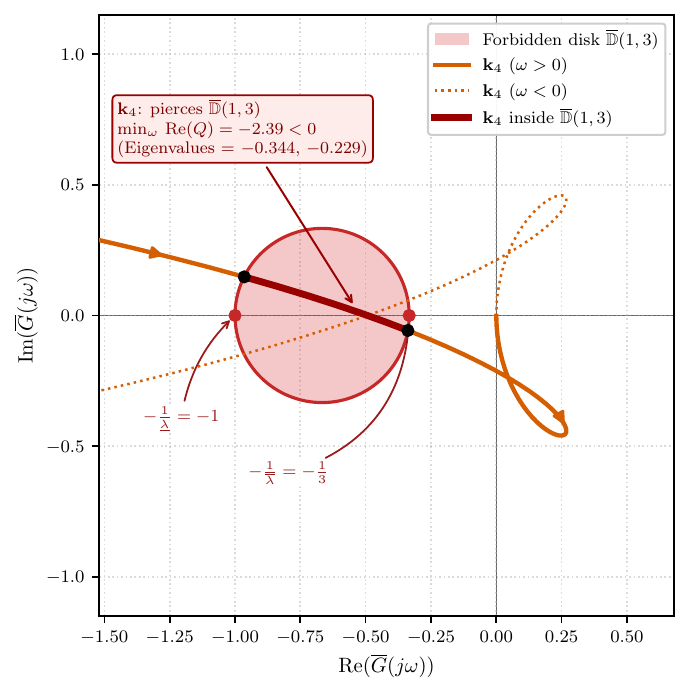}%
		\label{fig:circle_k4}%
	}
	\caption{Graphical verification of Thm.~\ref{thm:resilience} and Cor.~\ref{cor:no_integrator}: Circle Criterion and Nyquist plots of $G(j\omega)$ ($\overline{G}(j\omega)$) for $\lambda \in [1, 3]$ and controllers $\mathbf{k}_1$--$\mathbf{k}_4$.}
	\label{fig:circle_criterion_all}
\end{figure*}

Fig.~\ref{fig:circle_criterion_all} provides the corresponding graphical verification of the Circle Criterion via the Nyquist plots of $G(j\omega)$ (and $\overline{G}(j\omega)$ for the integrator-free controllers) relative to the closed disk $\overline{\mathbb{D}}(\underline{\lambda}, \overline{\lambda})$. Whereas the Nyquist loci of $\mathbf{k}_{1}$ and $\mathbf{k}_{2}$ remain strictly outside $\overline{\mathbb{D}}(\underline{\lambda}, \overline{\lambda})$, that of $\mathbf{k}_{3}$ encircles the disk and that of $\mathbf{k}_{4}$ pierces it, confirming that $\mathbf{k}_{3}$ and $\mathbf{k}_{4}$ violate the conditions of Thm.~\ref{thm:resilience} and Cor.~\ref{cor:no_integrator}, respectively.

\begin{table}[htb]
	\centering
	\footnotesize
	\begin{threeparttable}
		\caption{Numerical verification of Thm.~\ref{thm:resilience}, Cor.~\ref{cor:no_integrator} and associated stability criteria for $\lambda \in [1, 3]$ (\checkmark: satisfied; \xmark: violated).}
		\label{tab:numerical_verification}
		\renewcommand{\arraystretch}{1.15}
		\begin{tabular}{@{}l c c c l c@{}}
			\toprule
			& \makecell{Thm.~\ref{thm:KharitonovRobustStability} \\Cor.~\ref{cor:KharitonovRobustStability}}
			& \makecell{Hurwitz\tnote{$\dagger$}\\$\mathbf{A}_{\underline{\lambda}}, \mathbf{A}_{\overline{\lambda}}$}
			& \makecell{$\min_{\omega \in \mathbb{R}}$\\$\operatorname{Re}\!\big(\!Q(j\omega)\!\big)$}
			& \makecell[l]{Eigenvalues\\of $\mathbf{A}_{\underline{\lambda}}\mathbf{A}_{\overline{\lambda}}$}
			& \makecell{Thm.~\ref{thm:resilience}\\Cor.~\ref{cor:no_integrator}} \\
			\midrule
			$\mathbf{k}_1$ & \checkmark & \checkmark, \checkmark & $+0.26$ 			& \makecell[l]{$0.30 \pm 2.77j,$\\$0.05 \pm 0.08j$} 		& \checkmark \\ 
			$\mathbf{k}_2$ & \checkmark & \checkmark, \checkmark & $+0.28$ 			& \makecell[l]{$3.24,$\\$0.16 \pm 0.45j$} 					& \checkmark \\ 
			$\mathbf{k}_3$ & \xmark 	& \xmark, \xmark 		 & $\mathbf{+0.22}$ & \makecell[l]{$11.09,\; 0.02,$\\$-0.51 \pm 0.14j$} 		& \xmark \\ 
			$\mathbf{k}_4$ & \xmark 	& \xmark, \checkmark 	 & $\mathbf{-2.39}$ & \makecell[l]{$9.54$,$\mathbf{-0.34}$,\\$\mathbf{-0.23}$} 	& \xmark \\ 
			\bottomrule
		\end{tabular}
		\begin{tablenotes}[flushleft]
			\footnotesize
			\item[$\dagger$] For integrator-free controllers ($\kappa_\phi = 0$), $\mathbf{A}_{\underline{\lambda}}$ and $\mathbf{A}_{\overline{\lambda}}$ denote the reduced $3 \times 3$ companion matrices $\overline{\mathbf{A}}_{\underline{\lambda}}$ and $\overline{\mathbf{A}}_{\overline{\lambda}}$, respectively.
		\end{tablenotes}
	\end{threeparttable}
\end{table}

\begin{figure}[htb]
        \centering
        \includegraphics[width=0.95\linewidth]{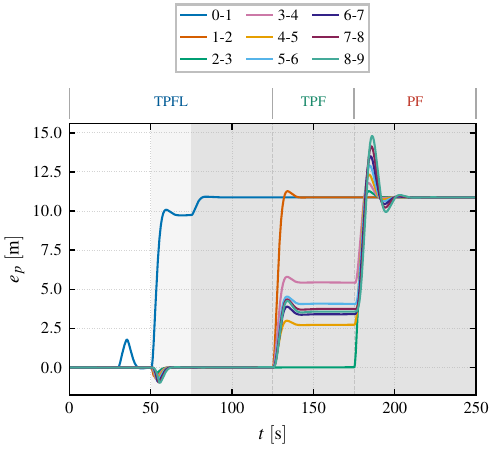}
        \caption{Performance without an integrator for TPFL $\rightarrow$ TPF $\rightarrow$ PF with controller $\mathbf{k}_{2}$. The vertical dashed lines denote the switching instants. Although stable, there is a steady-state error.}
        \label{fig:PrelimResultsTopologyChangeNoInteg}
    \end{figure}

\begin{figure}[htb]
        \centering
        \includegraphics[width=0.95\linewidth]{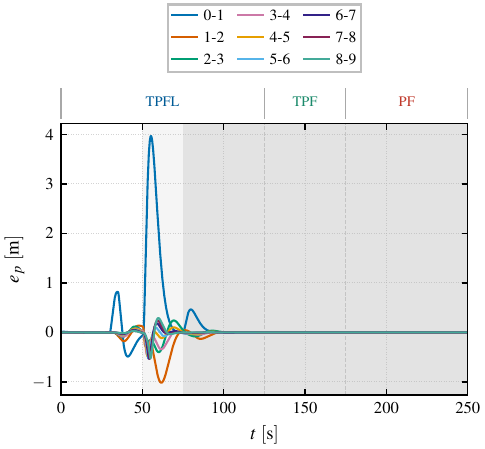}
        \caption{Performance with an integrator for TPFL $\rightarrow$ TPF $\rightarrow$ PF with controller $\mathbf{k}_{1}$. The vertical dashed lines denote the switching instants. Stability and zero steady-state error.}
        \label{fig:PrelimResultsTopologyChangeInteg}
    \end{figure}

Figs.~\ref{fig:PrelimResultsTopologyChangeNoInteg} and~\ref{fig:PrelimResultsTopologyChangeInteg} present the followers' spacing errors computed with respect to the leader for controllers $\mathbf{k}_{2}$ ($\kappa_{\phi} = 0$) and $\mathbf{k}_{1}$ ($\kappa_{\phi} > 0$), respectively, under the parametric mismatches, external disturbances, and topology switches described previously. Both controllers are verified in Tab.~\ref{table:CheckControllersKharitonov} as resilient to the applied topology transitions, ensuring platoon stability. Moreover, incorporating integral action ($\mathbf{k}_{1}$) enables the platoon to compensate for the spacing errors induced by missing communication links, as seen in Fig.~\ref{fig:PrelimResultsTopologyChangeInteg}.
	
\subsection{Arbitrary Topology Switching}
	
	This section evaluates the proposed controllers under the arbitrarily fast topology switching supported by Thm.~\ref{thm:resilience}. To emulate a realistic operating scenario, we subject the platoon to arbitrary, uncoordinated topology transitions representing communication disruptions caused, for instance, by environmental interference, temporary link loss, insufficient transmission power to reach distant vehicles, or intentional, systematic link-blocking attacks by malicious agents.
	
\begin{figure}[h]
	\centering
        \subfloat[Topology signal switching over time.]{\includegraphics[width=0.9\columnwidth]{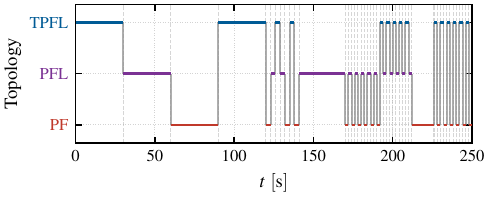} \label{subfig:switching_topology_time}} \\
        \subfloat[Switching topology with controller $\mathbf{k}_{2}$.]{\includegraphics[width=0.9\columnwidth]{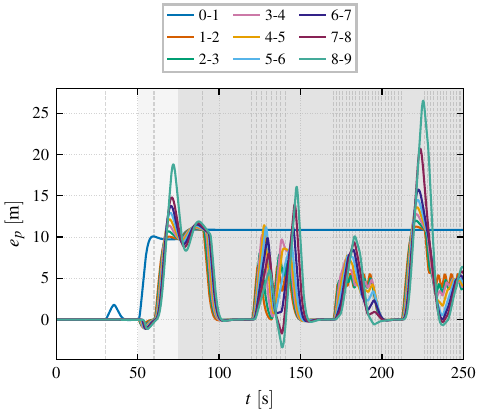} \label{subfig:switching_topology_k2}} \\
        \subfloat[Switching topology with controller $\mathbf{k}_{1}$.]{\includegraphics[width=0.9\columnwidth]{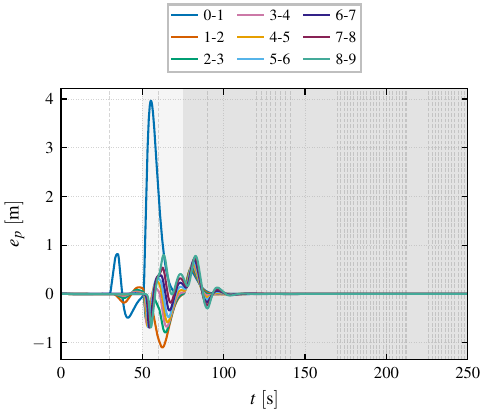} \label{subfig:switching_topology_k1}} \\
	\caption{Slow and Fast switching of the communication topology: (a) switching signal (b) result without integral action and (c) with integral action. Vertical dashed lines detones the switching instants.}
	\label{fig:switching_topology}
	\end{figure}

	Retaining the same platoon size and external disturbances as in the previous experiments, we arbitrarily switch the communication topology among \acs{TPFL}, \acs{PFL}, and \acs{PF}. Figure~\ref{subfig:switching_topology_time} shows the resulting switching signal, which begins in a slow-switching regime before transitioning to fast switching.
    
    Figure~\ref{subfig:switching_topology_k2} shows the results for controller $\mathbf{k}_{2}$ from Tab.~\ref{table:KharitonovControllerGains}. Although the spacing errors remain bounded and platoon stability is preserved, topology switching induces non-negligible spacing errors. Over certain intervals, vehicles drift farther apart, violating the desired spacing policy. This behavior degrades efficiency (e.g., higher fuel consumption), reduces passenger comfort due to abrupt acceleration changes, and introduces safety and connectivity risks, specifically, allowing human-driven vehicles to intrude into the platoon or causing vehicles to drift beyond the network's communication range.
    
    In contrast, employing controller $\mathbf{k}_{1}$ from Tab.~\ref{table:KharitonovControllerGains}, which incorporates integral action, markedly improves performance, see Fig.~\ref{subfig:switching_topology_k1}. Even under extreme, arbitrarily fast switching among communication topologies, $\mathbf{k}_{1}$ guarantees both internal stability and convergence of the spacing errors to zero. As a result, the platoon adheres to the desired spacing policy, provides a smoother ride, enhances safety by lowering collision risk, and significantly attenuates the disturbances induced by random network switching.
    
    Observe that the stronger the disturbances acting on the platoon, the more critical the neighboring-vehicle state information transmitted over the network becomes. This effect is evident when comparing the spacing errors before and after $\SI{50}{\s}$: initially, only parametric mismatches and the leader's acceleration perturb the platoon, whereas after $\SI{50}{\s}$, road slope and wind speed also act on the formation.
    
%% file: Contents/Sections/7_conclusions.tex
We have proposed a new control law and design algorithm to ensure the internal stability of vehicular platoons, a key emerging type of Intelligent Transportation Systems. 

By modeling communication changes or failures as interval uncertainties, we designed controllers that are resilient to topological variations in data exchange and robust against external and distributed disturbances by using the integral of the spacing errors. The design is based on easily verifiable inequalities ang eigenvalue computations.
Our findings reveal that, as long as the spacing error is kept at zero in the face of disturbances, topological changes have little effect on the stability of the system.

Important future research directions include analyzing the disturbance string stability when multiple vehicles are affected, obtaining less conservative controller thresholds that ensure necessity rather than just sufficiency, and accounting for time delays in the communication network.